\documentclass[longbib,twocolumn]{aastex701}

\usepackage{amsmath}

\usepackage{tikz}
\usetikzlibrary{arrows.meta,positioning,calc}

\submitjournal{PSJ}

\begin{document}

\title{Multiphase tides in a solidifying Hadean Earth rapidly drive the Moon beyond 20 Earth radii}

\correspondingauthor{Marijn R. van Dijk}
\author[orcid=0009-0005-6677-1929, sname={van Dijk},gname=Marijn]{Marijn R. van Dijk}
\affiliation{Kapteyn Astronomical Institute, University of Groningen, Groningen, The Netherlands}
\email[show]{m.r.van.dijk.3@student.rug.nl}

\author[orcid=0000-0001-7864-6627, gname=Mohammad,sname=Farhat]{Mohammad Farhat}
\affiliation{Department of Astronomy, University of California, Berkeley, Berkeley, CA 94720-3411, USA  }
\affiliation{Department of Earth and Planetary Science, University of California, Berkeley, Berkeley, CA 94720-4767, USA}
\email{farhat@berkeley.edu}

\author[orcid=0000-0002-8368-4641, gname=Harrison, sname='Nicholls']{Harrison Nicholls}
\affiliation{Institute of Astronomy, University of Cambridge, Cambridge, CB3 0HA, United Kingdom}
\email{harrison.nicholls@ast.cam.ac.uk}

\author[orcid=0000-0002-3286-7683, gname=Tim,sname=Lichtenberg]{Tim Lichtenberg}
\affiliation{Kapteyn Astronomical Institute, University of Groningen, Groningen, The Netherlands}
\email{tim.lichtenberg@rug.nl}

\begin{abstract}
The Moon formed close to a hot, largely molten Earth, but how a solidifying Earth dissipates the lunar tide remains unclear. We ask how far the Moon recedes during mantle crystallization, how tides alter that crystallization, and whether evection can remove a giant impact's excess angular momentum (AM). We present \texttt{Obliqua}, a multiphase tidal framework for solid, partially molten and fluid layers, and couple it self-consistently to the interior, atmosphere and outgassing models of \texttt{PROTEUS}, with the coplanar Earth–Moon tidal and evection equations. We vary mantle oxygen fugacity, the Rayleigh drag that damps magma tidal flows, and Earth's initial spin. For an isolated Earth–Moon system, the Moon recedes rapidly to $22$--$43\,R_\oplus$ (about one-third to two-thirds of its present distance) within $1$--$10$\,Myr. This happens in two episodes: first while the Earth's mantle is molten and fluid drag dominates dissipation, and again as shear dissipation strengthens near the Maxwell relaxation peak of the crystallizing mantle. More reduced mantles outgas atmospheres that slow cooling, prolonging this second episode and the recession. Tidal heating delays crystallization by only 3--8\,\%. Matching Earth's modeled day length to a later water ocean-tide history gives a handover window that overlaps the ages of Hadean zircons interpreted as evidence for surface water. With solar perturbations included, the evection resonance sheds less than half the initial excess AM left by a high-AM impact, even with quasi-resonance after capture. Reproducing the present system therefore requires another mechanism for AM loss or a Moon-forming impact that leaves less AM.
\end{abstract}

\section{Introduction} 

Leading lunar formation hypotheses predict tremendous energy release into the terrestrial mantle, capable of inducing partial or complete (re)melting of the Earth's interior \citep{NAKAJIMA2015286, Lock2018, Canup2023, Nakajima2021EPSL}. The presence of such global or regional magma oceans is supported by detection of low-velocity zones deep in the terrestrial mantle \citep{willams_deep_1996, labrosse_core_2003, labrosse_deep_2007}, and Fe-isotope data \citep{Williams2021SciA}. Compositional measurements of KREEP elements in Lunar samples further support a molten origin \citep{https://doi.org/10.1029/RG017i001p00073, https://doi.org/10.1029/2000JE001336, Borg2004}. During and after the impact, the mantle, core, and atmosphere re-equilibrate through a series of redox steps \citep{Deguen2014, Landeau2016NatGeo, Landeau2021EPSL} that are intricately linked to the composition of the outgassed primitive atmosphere \citep{Suer2023, Bower2025, Lichtenberg2025TOG3}, and hence to the surface conditions for the origin of life \citep{2002PNAS...9914628M, 2020CSysC...2...35B, Sasselov2020SciA, Ianeselli2022, Miyazaki2022, Rout2025, vanDijk_2026}. The resulting mantle oxidation state nonetheless remains poorly constrained \citep{Lichtenberg2023PP7}.

The lifetime of the magma ocean is set by the balance between interior heating and radiative cooling to space. Interior-dynamics models \citep{ABE199727, 2000orem.book..323S} and coupled interior--atmosphere models \citep{1985LPSC...15..545A, ZAHNLE198862, Hamano2013, Lichtenberg2021, Nicholls_2024_JGRP} show that the greenhouse effect of an outgassed secondary atmosphere can substantially prolong solidification. Because melt fraction and thermal state feed back on each other, the crystallization sequence is history-dependent and must be followed with evolutionary models \citep{ZAHNLE201574}. Tides add a heat source whose strength depends strongly on the thermal state. In a fully molten mantle, viscosity is low and magma waves dissipate energy through internal drag processes \citep{farhat2025tides, Farhat_2026}. As the mantle cools, its viscosity rises \citep[e.g.][]{costa2009model} and shear dissipation becomes efficient \citep{Hay_2019}. Near the critical melt fraction, the mantle changes from fluid-like flow to viscous creep: a solid skeleton forms that dissipates energy through compaction \citep{hay2025}, while melt percolating through it adds Darcy dissipation \citep{farhat2025tides, hay2025}. Using a simplified tidal model, \citet{vanDijk_2026} showed that tidal heating can prolong the Hadean magma ocean by several tens of Myr, depending on tidal strength and mantle redox state. The tidal strength, however, itself depends on the evolving lunar orbit.

Lunar tides slow the Earth's rotation and, through conservation of angular momentum, push the Moon outward, so the Moon probably formed near the Earth's Roche limit \citep[e.g.][]{canup2001origin, canup2004dynamics}, when tides were far stronger than today \citep{farhat2025tides}. The leading explanation for the near-identical isotopic composition of the Earth's mantle and the Moon is a high-angular-momentum giant impact \citep{cuk2012making, https://doi.org/10.1002/2016JE005239, Lock2018, Canup2023}, which leaves the Earth--Moon system with substantially more angular momentum than it has today. This excess must then be shed after a giant impact, for example to the Sun through secular resonances \citep{Touma_1998, cuk2012making, WISDOM2015138, cuk2016tidal, TIAN201790, rufu2019}. One proposed route for shedding this excess is the evection resonance, met when the lunar pericentre precesses with a period of one year, the orbital period of the Earth. The Sun then pulls on the elongated lunar orbit at the same orbital phase every year, so its small tugs add up rather than cancel. Inside the resonance, solar torques excite the lunar eccentricity and transfer angular momentum from the Earth--Moon system to its heliocentric orbit \citep{Touma_1998, cuk2012making, rufu2019}. Whether the system is captured, and how much angular momentum it loses, depends on how fast the Moon migrates through the resonance and on the tidal response of both bodies, so the early migration rate is central to this scenario. How efficiently evection can shed angular momentum has recently been questioned \citep{Rufu_2026}.

Prior models yield widely divergent predictions for early lunar migration, placing the Moon at 
$\sim 7$--$9 \, R_\oplus$ after magma-ocean solidification without atmospheric blanketing \citep{KORENAGA2023115564}, beyond $\sim 40 \, R_\oplus$ with a steam-blanketed cooling atmosphere \citep{ZAHNLE201574}, or at $\sim 25 \, R_\oplus$ within $10^4$--$10^5$\,yr using a fluid magma-ocean treatment \citep{farhat2025tides}, highlighting large model-dependent uncertainties across existing approaches. How far could the Moon recede while the Earth's mantle crystallized, how much do tides affect the crystallization under an outgassed atmosphere, and could evection remove enough angular momentum to reconcile a high-angular-momentum impact with the present Earth--Moon system? Here, we address these questions by presenting a unified tidal framework that self-consistently computes the tidal response of the early Earth across the fluid, mush, and solid phases, and couple it to the Earth's magma ocean, atmosphere, and the Earth--Moon orbit. With this framework, we \textit{i)} compute the strength and localization of tidal heating and its effect on magma ocean solidification and atmospheric composition, \textit{ii)} track the early lunar orbital migration, and \textit{iii)} constrain angular-momentum transfer through the evection resonance.

\section{Methodology}\label{sec:methodology}

\subsection{Overview}\label{sec:models_proteus}

We introduce \texttt{Obliqua}\footnote{\url{https://github.com/FormingWorlds/Obliqua}}, a tidal framework that computes the response of a radially layered planet with solid, partially molten (mush) or fluid layers, stacked in any order. \texttt{Obliqua} computes the deformation of each layer and  resolves its phase-dependent dissipation channels: shear and bulk dissipation in the solid based on gravito-viscoelastic theory \citep{TAKEUCHI1972217, sabadini2016global}; shear, bulk and Darcy dissipation in the poroviscoelastic mush  \citep{hay2025}; and Rayleigh drag in layers with a fluid-like response at the forcing frequency \citep{1980GeoJ...61..573W, Auclair2019,farhat2025tides}. We extend the Henyey relaxation method \citep{kobayashi2007new, KORENAGA2025116756} to solve the coupled deformation system of all layers self-consistently. For every tidal mode of degree $n$, order $m$ and harmonic $s$, \texttt{Obliqua} returns the complex Love numbers and the three-dimensional heating distribution.

\begin{figure*}
    \centering
    \includegraphics[width=\linewidth]{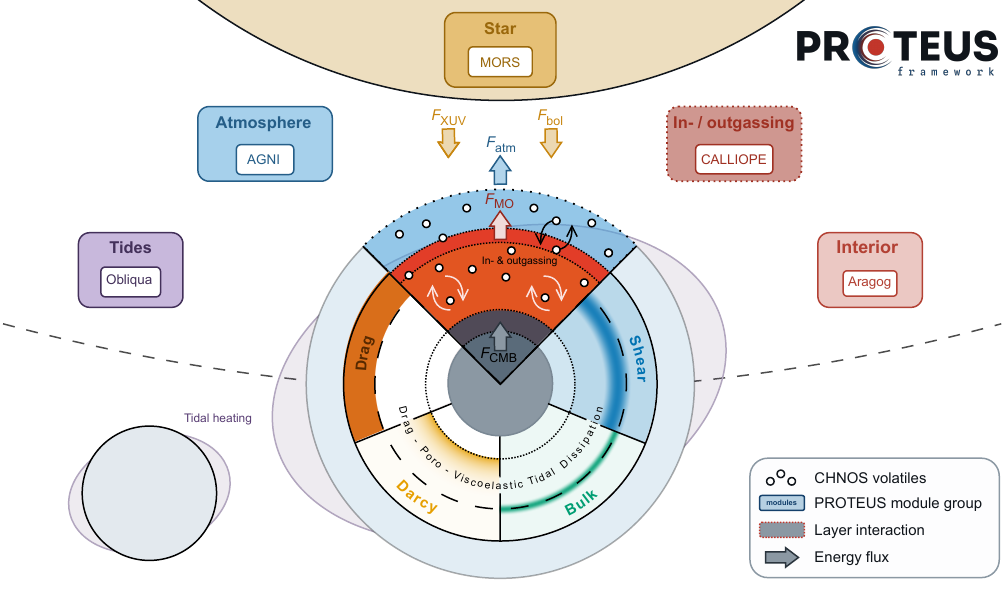}
    \caption{Schematic of the coupled interior-atmosphere-orbit evolutionary framework \texttt{PROTEUS}. The modules used in this study are shown in boxes: tides (\texttt{Obliqua}), atmospheric climate (\texttt{AGNI}), stellar evolution (\texttt{MORS}), volatile in- and outgassing (\texttt{CALLIOPE}), and interior thermal evolution (\texttt{Aragog}). Modules exchange energy fluxes at each interface, from core cooling ($F_\mathrm{CMB}$) and magma-ocean heat loss ($F_\mathrm{MO}$) to radiation to space ($F_\mathrm{atm}$) and stellar irradiation ($F_\mathrm{bol}$, $F_\mathrm{XUV}$), while volatiles are outgassed into the atmosphere. The lower slices show where each tidal dissipation channel in \texttt{Obliqua} heats the fluid, mush and solid mantle (qualitative; dotted: phase boundaries, dashed: base of the dragged region), driven by the lunar tide.}
    \label{fig:proteus_schematic}
\end{figure*}

We couple \texttt{Obliqua} to the \texttt{PROTEUS} framework\footnote{\url{https://proteus-framework.org/}} (see Figure~\ref{fig:proteus_schematic}), which evolves the interior, outgassing and atmosphere of a rocky planet \citep{Lichtenberg2021, Nicholls_2024_JGRP, Nicholls2025c, nicholls_constrainin_2026}. At every coupling step, \texttt{Obliqua} uses the Earth's current interior structure to  compute its Love number spectrum and the radial tidal heating profile that enters the mantle energy balance. For the Moon, we precompute the Love number spectrum using a prescribed interior held fixed throughout a given run. We then use the spectra of both bodies in the coplanar tidal equations of \citet{Correia2022-yx} to evolve their spins and the lunar orbit.

We use the \texttt{AGNI}\footnote{\url{https://github.com/nichollsh/AGNI}} radiative-convective model \citep{Nicholls2025} to calculate the atmospheric temperature profile and the net heat flux available for mantle cooling. At the top of the atmosphere, this net flux is the outgoing longwave radiation minus the absorbed stellar flux. \texttt{AGNI} uses two-stream radiative transfer with correlated-$k$ opacities and mixing-length convection, allowing deep radiative layers to form \citep{Nicholls_2025_MNRAS}. At each simulation time step, we set the gas mixing ratios by equilibrium with the surface melt and assume they are uniform with altitude. We neglect clouds, condensation and time-dependent photochemistry.

Volatile exchange between the interior and atmosphere is modeled via \texttt{CALLIOPE}\footnote{\url{https://github.com/FormingWorlds/CALLIOPE}} \citep{Bower2022PSJ, SOSSI2023117894, Nicholls_2024_JGRP, nicholls_tides_2025, Nicholls2025c, lichtenberg2026superearthinteriorsshrink10, Postolec2026}, using thermochemical-solubility equilibrium laws for H$_2$O, CO$_2$, N$_2$, S$_2$, SO$_2$, H$_2$S, NH$_3$, H$_2$, CH$_4$, CO, and O$_2$ \citep{GAILLARD2022117255, Dixon1995, Oneill2002, ARDIA201352, Armstrong2015, dasgupta_nitrogen_2022}. We treat the vigorously convecting magma ocean as chemically homogeneous and in continuous thermodynamic equilibrium with the atmosphere, with volatile exchange regulated by surface pressure.

We use \texttt{Aragog}\footnote{\url{https://github.com/FormingWorlds/aragog}} \citep{lichtenberg2026superearthinteriorsshrink10} to compute the evolving radial profiles of mantle temperature and melt fraction used by \texttt{Obliqua}. 
As the entropy-based successor to \texttt{SPIDER} \citep{Bower_2018, Bower_2019, Bower2022PSJ}, \texttt{Aragog} uses $C^\infty$ regularisation across sharp interior phase boundaries to preserve integrability \citep{lichtenberg2026superearthinteriorsshrink10}, treats convection with mixing-length theory, and includes heat transport by conduction, phase mixing, and gravitational settling. It provides the permeability $k$ from the three-regime law of \citet{Bower_2018}, with a grain size of 1\,mm. The \texttt{PALEOS} MgSiO$_3$ equation of state \citep{attia2026paleosmultiphaseequationsstate} supplies the mantle thermodynamic properties (density $\rho$, heat capacity, thermal expansivity and adiabatic gradient). We set the solidus temperature to $80\%$ of the liquidus. The metal core contains $32.5\%$ of Earth's mass \citep{allegre2001chemical, Krijt2023-st}. We prescribe its specific heat capacity as $ 450$\,J\,kg$^{-1}$\,K$^{-1}$ and compute its bulk density, following \citet{lichtenberg2026superearthinteriorsshrink10}. 

The mantle is initialised fully molten on an isentrope of $10646$\,J\,kg$^{-1}$\,K$^{-1}$, at least 500\,K above the liquidus at every depth. The initial temperatures are 4277\,K at the surface and 6573\,K at the core-mantle boundary. The depth at which crystallization begins depends on the liquidus \citep{Bower_2018}, cumulate grain size \citep{ballmer_recon_2017, SOLOMATOV201581}, and mixing length \citep{Bower_2019}. With our adopted liquidus, constant mixing length and fixed grain size, fractional crystallization proceeds from the base of the mantle upward \citep{elkins2008linked, Lichtenberg2023PP7}.

\subsection{Mantle viscosity and elastic moduli}\label{sec:visc_and_elas}

As the mantle cools, crystals suspended in the melt form a load-bearing framework. We allow this framework to form at a different melt fraction from the steep rise in shear viscosity. The shear viscosity law uses the local melt mass fraction $\phi$ from \texttt{Aragog}. For crystal packing and the elastic moduli, we use the melt volume fraction $v$, given by 
\begin{equation}
    v = \frac{\phi\,\rho_\mathrm{sol}}{\phi\,\rho_\mathrm{sol} + (1-\phi)\,\rho_\mathrm{liq}} ,
    \label{eq:v_of_phi}
\end{equation}
where $\rho_\mathrm{sol}$ and $\rho_\mathrm{liq}$ are the solid and melt densities on their respective sides of the melting curve, evaluated at the local pressure using the \texttt{PALEOS} MgSiO$_3$ equation of state \citep{attia2026paleosmultiphaseequationsstate}.

Crystals can form a connected network before reaching maximum packing \citep[see e.g.,][]{SAAR2001367}. We set the melt volume fraction at which this framework forms during cooling to $v_\mu=0.6$ ($40\%$ crystals by volume). The shear viscosity $\eta$ rises steeply as the crystals approach their packing limit \citep{costa2009model}. We adopt a packing limit of $55\%$ crystals by volume \citep{MADER2013135, SAAR2001367}, giving a characteristic melt volume fraction $v_\eta=0.45$ for the viscous transition.

We adopt shear viscosities of $\eta_\text{liq} = 10^{2}$\,Pa\,s for the melt and $\eta_\text{sol} = 10^{22}$\,Pa\,s for the solid \citep{costa2009model, lichtenberg2026superearthinteriorsshrink10}. Between these end members, $\log_{10}\eta$ is interpolated using a hyperbolic tangent in the melt mass fraction, with midpoint $\phi_\eta=0.43$ and width parameter $0.15$. The bulk viscosity $\zeta$ follows from the shear viscosity $\eta$ as \citep{PRUDHOMME1978261, Simpson2010}
\begin{equation}
    \zeta = \frac{4}{3}\,\eta\,\frac{1-v}{v}.
    \label{eq:zeta}
\end{equation}
Because $\zeta$ diverges as $v \to 0$, we floor $v$ to $10^{-15}$. 

At local pressure $P$ and temperature $T$, the \texttt{PALEOS} tables provide the adiabatic bulk moduli of the solid $\kappa_\mathrm{sol}(P,T)$, and the melt $\kappa_\mathrm{liq}(P,T)$. We calculate the solid shear modulus $\mu_\mathrm{sol}$ using the finite-strain law of \citet{Stixrude2005}, evaluated for the stable \texttt{PALEOS} phase with its reference volume and bulk modulus, and the shear and Debye parameters of \citet[their Table~C1]{10.1093/gji/ggae126}. For the melt, we adopt an unrelaxed shear modulus $\mu_\mathrm{liq}=10^{10}$\,Pa \citep{Dingwell1989-mc}.

We calculate the effective elastic moduli of the crystal--melt aggregate using a critical-porosity approach based on the modified Voigt and Reuss averages of \citet{Nur1998-fb}, following the framework--suspension distinction discussed by \citet{10.3389/feart.2022.970131}. With $x \equiv v/v_\mu$, the shear modulus is
\begin{equation}
    \mu =
    \begin{cases}
        (1-x)\,\mu_\mathrm{sol} + x\,\mu^-_\mathrm{HS}(v_\mu), & x < 1,\\
        \mu^-_\mathrm{HS}(v), & x \ge 1,
    \end{cases}
    \label{eq:modified_voigt_mu}
\end{equation}
where $\mu^-_\mathrm{HS}$ is the Hashin--Shtrikman (HS) lower bound of the two phases \citep{1963JMPSo..11..127H}. Above $v_\mu$ the mush is a suspension and its shear modulus is this bound. Below $v_\mu$ it varies linearly between the solid and the bound at the critical fraction (the modified Voigt average), clipped to lie between the HS lower and upper bounds. 

The poro-viscoelastic equations take three bulk moduli: that of the grains, $\kappa_\mathrm{sol}$; that of the drained framework, $\kappa_d$; and that of the melt, $\kappa_\mathrm{liq}$. We treat the pores as empty when calculating the drained bulk modulus $\kappa_d$ and write the modified Voigt estimate as
\begin{equation}
    \kappa_d =
    \begin{cases}
        \min\!\left[(1-x)\,\kappa_\mathrm{sol},\ \kappa^+_\mathrm{HS,void}(v)\right], & x < 1,\\
        0, & x \ge 1,
    \end{cases}
    \label{eq:kappa_d}
\end{equation}
where $\kappa^+_\mathrm{HS,void}$ is the HS upper bound for a solid with empty pores. The undrained bulk modulus $\kappa_u$ of the melt-saturated framework follows from \citet{gassmann1951elastizitaet},
\begin{equation}
\begin{gathered}
    \kappa_u = \kappa_d + \frac{\alpha^2}{S}, \qquad
    \alpha = 1 - \frac{\kappa_d}{\kappa_\mathrm{sol}}, \\
    S = \frac{v}{\kappa_\mathrm{liq}} + \frac{\alpha - v}{\kappa_\mathrm{sol}},
\end{gathered}
    \label{eq:kappa_u}
\end{equation}
with $\alpha$ the Biot coefficient and $S$ the storativity (the inverse of the Biot modulus, in Pa$^{-1}$). The storativity is the volume of melt that a unit volume of mush takes up per unit rise in pore pressure at fixed total volume of the mush.

\subsection{Visco-elastic response of the interior}\label{sec:tides}

We describe the visco-elastic response through the creep function $J(t)$, which relates the strain of the material to the tidal stress. In the frequency domain, visco-elasticity enters by replacing the unrelaxed shear and bulk moduli by complex moduli that depend on the forcing frequency $\sigma$, $\mu \rightarrow \tilde{\mu}(\sigma)$ and $\kappa \rightarrow \tilde{\kappa}(\sigma)$. A fully elastic body, with $J = 1/\mu$, stores the tidal work in its deformation and returns it later: the imaginary parts of the moduli vanish and no energy is dissipated. The simplest model with viscous creep is the Maxwell model,
\begin{equation}
    J(t) = \frac{1}{\mu}\left[ 1 + \frac{t}{\tau_\text{M}} \right],
\end{equation}
with the Maxwell time $\tau_\text{M} = \eta/\mu$. For the bulk modulus the shear viscosity is replaced by the compaction viscosity $\zeta$ \citep{Ricard2001, Simpson2010, Schmeling2012-pj, Kervazo2021, hay2025}. The Maxwell model describes the viscous regime at low forcing frequencies. At the tidal  frequencies relevant to the early Earth--Moon system ($10^{-7}$ to $10^{-3}$\,s$^{-1}$; years to hours), the balance between viscous and elastic deformation depends on the local value of $|\sigma|\tau_\text{M}$, which changes as the mantle crystallizes. To include transient creep, we use the Andrade model \citep{Efroimsky2012-gu, Renaud_2018, Hay_2019},
\begin{equation}
    J(t) = \frac{1}{\mu}\left[ 1 + \frac{t}{\tau_\text{M}} + \left(\frac{t}{\tau_\text{A}}\right)^{\alpha_\text{A}} \right],
\end{equation}
where the Andrade timescale $\tau_\text{A}$ and the exponent $\alpha_\text{A}$ set the transient (anelastic) creep. Unlike the Maxwell model, it prevents the anelastic response from decaying rapidly at high viscosity, or equivalently at high forcing frequency. The exponent typically ranges from 0.2 to 0.4 for silicates and ices, and from 0.14 to 0.2 for partial melts \citep{Efroimsky2012-gu}. A shorter Andrade timescale $\tau_\text{A}$ increases the transient creep term \citep{2011JGRE..116.9008C, 2012ApJ...752...73M}. We take $\tau_\text{A} = \tau_\text{M}$ and $\alpha_\text{A} = 0.3$.

Following \citet{kaula1964}, we work in the frequency domain and expand the tidal quantities in spherical harmonics of degree $n$ and order $m$.

\subsection{Tidal response of the solid and mush interior}\label{sec:obliqua}

\begin{figure*}[tb]
    \centering
    \includegraphics[width=1\linewidth]{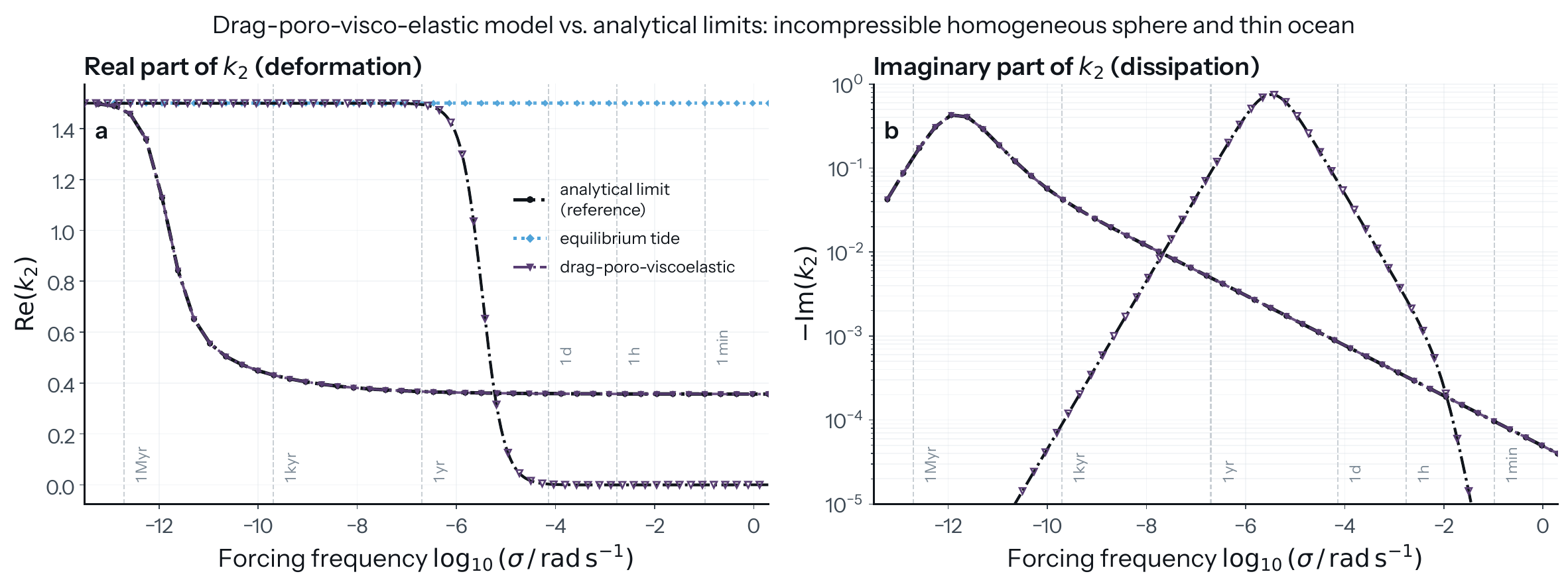}
    \caption{Tidal model comparison, showing the baseline analytical solution (reference) for a homogeneous incompressible ($\kappa \to \infty$) solid sphere \citep{love1911some}, thin magma ocean \citep{farhat2025tides}, equilibrium tide \citep[$\sigma \to 0$;][]{SAITO1974123}, and radially resolved drag-poro-viscoelastic model using the Henyey relaxation method (App.~\ref{sec:numerical_strats}). Here we assume an Andrade rheology, and find overall good agreement between the models, given a radial resolution of 100 layers, and an angular resolution of 20$^\circ$. The Henyey relaxation method enforces a minimal separation of 30 m and a maximum of 300 m between grid points. Additional corrections to the motion matrix due to inertia are ignored in this comparison ($\propto \sigma^2 \to 0$; see Appendix~\ref{sec:motion_matrix}).}
    \label{fig:k2_benchmark}
\end{figure*}

In gravito-elastic tidal theory the tidal deformation on Earth due to the Moon is calculated by solving a set of coupled ordinary differential equations \citep{TAKEUCHI1972217, sabadini2016global}
\begin{equation}\label{eq:BVP}
    \frac{d\pmb{y}_{n,m}(r)}{dr} = \pmb{A}_n (r) \pmb{y}_{n,m}(r) - \pmb{f}_{n,m}(r)
\end{equation}
with motion matrix $\pmb{A}_n$ (see Appendix~\ref{sec:motion_matrix}). Within each layer, $\pmb{f}_{n,m}=0$. At a phase boundary, this term represents any jump in the state vector required by the interface conditions (Appendix~\ref{sec:general_interface}). The tidal forcing enters through the surface boundary condition. The $y$-functions form a state vector at every radius
\begin{equation}\label{eq:y_functions}
    \pmb{y}_{n,m} = (U_{n,m} , V_{n,m} , X_{n,m} , Y_{n,m}, -\Phi_{n,m}, \Psi_{n,m} )^T
\end{equation}
where $U$ and $V$ are the radial and tangential displacements, $X$ and $Y$ the radial and tangential stresses, $\Phi$ the potential and $\Psi$ the potential stress. By extension, the seventh and eighth $y$-functions are \citep{hay2025}
\begin{equation}\label{eq:y_functions_mush}
    \pmb{y}_{n,m} = (\hdots, P_{n,m}, W_{n,m})^T
\end{equation}
where $P_{n,m}$ is the pore pressure and $W_{n,m}$ is the radial melt flux relative to the solid matrix. The potential stress is defined as
\begin{equation}
    \Psi_{n,m} = -\left(\partial_r + \frac{n+1}{r}\right) \Phi_{n,m} - 4\pi G ( \rho U_{n,m} + \rho_\text{liq} W_{n,m} ).
\end{equation}
where $\rho$ and $\rho_\text{liq}$ are the background densities of the aggregate and the melt, respectively. The tidal Love number follows from the surface solution as $k_n = y_5(R) - 1$ \citep{sabadini1982, Michel2021-ux}. The relations are identical for the surface mass load Love number, $k'_n$. The $y$-functions at the surface are subject to case specific boundary conditions. For the general case, if we denote $P$ as an external pressure, $U'$ as an external potential (corresponding to a surface mass load), $U$ as an external (tidal) potential, and $\tau$ as a tangential component of traction, we can write the general boundary conditions for a given $n$th degree as \citep{Michel2021-ux, sabadini2016global}
\begin{align}
y_{3}(R) &= - \frac{(2n + 1)g(R)}{4 \pi G R} \left[\frac{G}{R}U'_n\right] - P_n \label{eq:bound} \\
y_{4}(R) &= \tau_n \\
y_{6}(R) &= \frac{2n+1}{R} \left(U_n + \left[\frac{G}{R}U'_n\right] \right) \label{eq:bound_14}
\end{align}
where $g(R)$ is the surface gravity. We obtain the dimensionless Love numbers $k_n$ and $k'_n$ by setting, respectively, $(U, U', \tau, P)$ to $(1,0,0,0)$ and $(0,1,0,0)$. The appropriate potential is later factored in to recover the proper dimensionality of the associated heating profile. At the core--mantle boundary the solution is a combination of the analytical solutions for a homogeneous core (Appendix~\ref{sec:core_vectors}).

In case of porous layer(s), we expand the 6–vector solution at $r_i^-$ into the spheroidal 8–vector solution at $r_i^+$. The elementary boundary conditions to be imposed on the poro-viscoelastic solution vector are as follows. At a face between a solid and a mush the pore pressure is free and the radial Darcy flux vanishes \citep{hay2025}. With the upper sign for a mush above the solid and the lower sign for a mush below it,
\begin{equation}\label{eq:bound_down}
    \pmb{y}_{n,m}(r_i^\pm) - \pmb{f}_{n,m}(r_i^\pm) =
    \begin{pmatrix} \mathbf{I}_6 \\ \mathbf{0}_{2\times 6} \end{pmatrix}
    \pmb{y}_{n,m}(r_i^\mp)
\end{equation}
\begin{equation}
    \pmb{f}_{n,m}(r_i^\pm) = (0, 0, 0, 0, 0, 0, y_7(r_i^\pm), 0)^T .
\end{equation}
The first six components are continuous, the pore pressure $y_7$ on the porous side is left free, and $y_8(r_i^\pm) = 0$. In solid layers, we set the pore pressure $P_{n,m}$ and the relative radial melt flux $W_{n,m}$ to zero.

The numerical strategy, a Henyey style relaxation method \citep[see e.g.,][]{KORENAGA2025116756}, which we extend to the poro-viscoelastic case, is provided in Appendix~\ref{sec:numerical_strats}. We scale the constants and the variables in the equations of motion to be non-dimensional moderate values. This reduces the condition number of the motion matrix, as well as objects derived therefrom. For forcing frequencies below the inverse Hubble time ($\sim 10^{-18}$\,s$^{-1}$), where the dynamic formulation is singular, we use the equilibrium tide of \citet{SAITO1974123}. For a homogeneous incompressible sphere both solvers, for the viscoelastic and the poro-viscoelastic formulations, reproduce the analytical Love number of \citet{love1911some}
\begin{equation}\label{eq:love1911}
    k_n = \frac{1}{1 + \mu^*_n} \left( \frac{3}{2(n - 1)} \right), \qquad k_n' = -\frac{1}{1 + \mu^*_n}
\end{equation}
where $\mu^*_n = 4\pi(2n^2 + 4n + 3)R^4\,\tilde{\mu}(\sigma)/(3nGM^2)$ \citep{2014ApJ...795....7M}, to well within 0.5\% (Fig.~\ref{fig:k2_benchmark}).

The 3D global heating distribution is obtained based on the relations given in Appendix~\ref{sec:glob_heating_dist}. The appropriate units are factored in in Section~\ref{sec:potential}.

\subsection{Tidal response of the fluid interior}\label{sec:fluid_tides}

The fluid dissipates tidal energy by transferring momentum into processes that are not resolved in the model, such as turbulent friction \citep[e.g.,][]{farhat2025tides}. Following common practice in tidal models of shallow oceans \citep[e.g.][]{1980GeoJ...61..573W, Vallis06, Auclair2019, farhat2025tides}, we represent the combined effect of these processes by a linear Rayleigh drag with rate $\sigma_\text{R}$, so that gravity waves decay on a time-scale $\sigma_\text{R}^{-1}$. For forcing at frequency $\sigma$, the drag enters through the complex frequency
\begin{equation}\label{eq:complex_freq}
    \tilde{\sigma} = \sigma - i\sigma_\text{R}.
\end{equation}
In the motion matrix (Eq.~\ref{eq:motion_matrix6} and \ref{eq:motion_matrix8}), the drag acts on the horizontal motion only. In the tangential momentum column the inertia $-\rho\sigma^2 V$ becomes $-\rho\sigma\tilde\sigma V$, which changes a single entry of the motion matrix (Eq.~\ref{eq:A_drag}). We retain radial inertia and neglect the Coriolis force. The dragged region $\mathcal{D}(\sigma)$ consists of the layers that behave like a fluid at the forcing frequency, formally defined as satisfying the condition $\vert{}\mathfrak{I}[\tilde{\mu}(\sigma)]\vert{} > \vert{}\mathfrak{R}[\tilde{\mu}(\sigma)]\vert{}$.

A fluid carries little shear, so at a face between a solid and a fluid the tangential traction vanishes on both sides and the tangential displacement may jump (free slip). With the upper sign for a fluid above the solid and the lower sign for a fluid below it,
\begin{equation}\label{eq:freeslip_main}
    \pmb y_{n,m}(r_i^\pm) - \pmb f_{n,m}(r_i^\pm) = \tilde{\pmb I}_6\,\pmb y_{n,m}(r_i^\mp),
\end{equation}
\begin{equation}
    \pmb f_{n,m}(r_i^\pm) = (0, \pm[V]_i, 0, 0, 0, 0)^T ,
\end{equation}
with $\tilde{\pmb I}_6 = \mathrm{diag}(1, 1, 1, 0, 1, 1)$ and $Y(r_i^\mp) = 0$. The modified identity enforces $Y(r_i^\pm) = 0$, and $[V]_i = V(r_i^+) - V(r_i^-)$ is the slip.

At a face between a mush and a fluid the pores are also open. With the upper sign for a mush above the fluid and the lower sign for a mush below it,
\begin{equation}\label{eq:openpores}
    \pmb y_{n,m}(r_i^\pm) - \pmb f_{n,m}(r_i^\pm) =
    \begin{pmatrix} \tilde{\pmb I}_6 \\ \pmb 0_{2\times6} \end{pmatrix} \pmb y_{n,m}(r_i^\mp),
\end{equation}
\begin{equation}
\begin{split}
\pmb f_{n,m}(r_i^\pm) = \big(&-y_8(r_i^\pm),\ \pm[V]_i,\ 0,\ 0,\ 0,\ 0,\\
  & y_7(r_i^\pm),\ y_8(r_i^\pm)\big)^T ,
\end{split}
\end{equation}
with $Y(r_i^\mp) = 0$ and $y_7(r_i^\pm) = -y_3(r_i^\mp)$. The radial displacement of the fluid equals that of the mixture, $U_\mathrm{fluid} = U_\mathrm{mush} + W_\mathrm{mush}$, the pore pressure equals the fluid pressure, and the Darcy displacement $y_8(r_i^\pm)$ is free.

\begin{figure}[tb]
    \centering
    \includegraphics[width=1\linewidth]{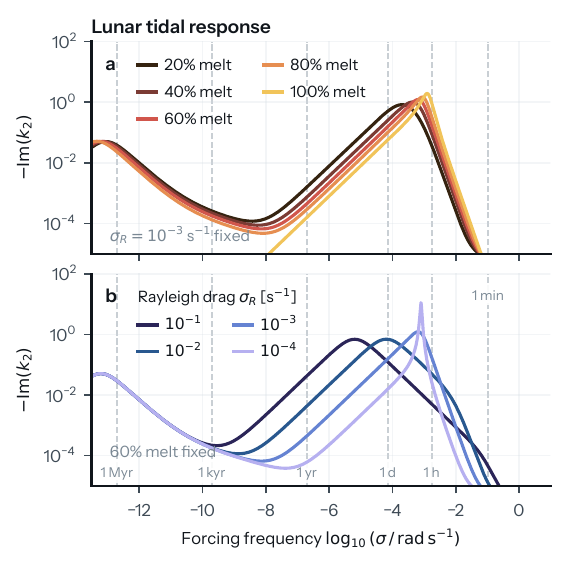}
    \caption{Tidal dissipation spectrum of the Moon, $-\mathfrak{I}(k_2)$, versus forcing frequency $\sigma$. (a) Lunar global melt fraction varied from 20\% to 100\% at fixed Rayleigh drag coefficient $\sigma_\text{R} = 10^{-3}$\,s$^{-1}$. (b) $\sigma_\text{R}$ varied from $10^{-1}$ to $10^{-4}$\,s$^{-1}$ at fixed melt fraction of 60\%. Weaker drag shifts the high-frequency peak to higher forcing frequencies and sharpens the relaxation peak, whereas a higher melt fraction mainly lowers the dissipation between the two peaks.}
    \label{fig:moon_spectra}
\end{figure}

\subsubsection{The Case of Uniform Ocean: Analytical Result}\label{sec:thin_ocean}

For a thin ($H \ll R$), incompressible, uniform fluid layer of density $\rho_\text{fluid}$ on a rigid floor, the horizontal flow does not depend on depth and the radial momentum balance is hydrostatic. Integrating the tangential momentum and continuity equations over the layer then reduces the column to the non-rotating depth-averaged (Laplace) tidal equations. For degree $n$ their response is governed by the speed of long gravity waves,
\begin{equation}
    \sigma_n = \sqrt{\frac{n(n+1) g H}{R^2}},
\end{equation}
and by the self-attraction of the layer,
\begin{equation}
    \xi_n = \frac{3}{2n+1} \frac{\rho_\text{fluid}}{\rho_\text{avg}},
\end{equation}
where $g$ is the gravity and $\rho_\text{avg}$ the mean density of the planet \citep{farhat2025tides}. The tidal Love number of the layer is
\begin{equation}\label{eq:fluid_LN}
    k_n = \frac{\xi_n\,\sigma_n^2}{(1 - \xi_n)\,\sigma_n^2 - \sigma\tilde{\sigma}} .
\end{equation}
Neglecting the self-attraction of the layer in the restoring force ($1 - \xi_n \to 1$) recovers the closed form of \citet{farhat2025tides}, $k_n = -\xi_n\sigma_n^2/(\sigma\tilde\sigma - \sigma_n^2)$. In the static limit Eq.~\ref{eq:fluid_LN} gives $k_n = \xi_n/(1 - \xi_n)$, compared with $k_n = \xi_n$ without self-attraction. For strong drag ($\sigma_\text{R} \gg \sigma_n$) the dissipation peaks at the relaxation maximum $\sigma_\text{RM} \approx (1 - \xi_n)\,\sigma_n^2/\sigma_\text{R}$. 

We use this uniform-ocean approximation across the prescribed lunar melt fractions. We place the ocean (Eq.~\ref{eq:fluid_LN}) on top of a homogeneous incompressible solid (Eq.~\ref{eq:love1911}). The response of the two layers combines as $k_n = k^{(\mathrm{solid})}_n + (1 + k'^{(\mathrm{solid})}_n)\, k^{(\mathrm{fluid})}_n$ \citep{2023A&A...680A..13A}, and we precompute one spectrum for each prescribed lunar interior and drag rate. Figure~\ref{fig:moon_spectra} shows the lunar tidal response computed with the uniform column model at different solidification stages and across a range of $\sigma_\text{R}$.

\subsection{Resultant Tidal Dissipation}\label{sec:potential}

Next we discuss the resultant tidal dissipation of the planet subject to the gravitational potential $U^\text{T}$ of a perturber with mass $M'$. The planet has spin rate $\Omega$, while the planet-perturber system has semimajor axis $a$, mean motion $n_\text{orb}=\sqrt{G(M+M')/a^3}$, and eccentricity $e$. The system is assumed fully coplanar, so that we set planetary obliquity and mutual orbital inclination to zero. The global tidal dissipation rate is then given by \citep{2023A&A...680A..13A}
\begin{equation}
    \mathcal{P}_\text{T} = -\frac{R_\text{p}}{4 \pi G} \sum^\infty_{s=-\infty} \sum^\infty_{n=2} \sum^n_{m=-n} (2n+1) \sigma^s_m |U^{\text{T}; s}_{n,m}|^2 \mathfrak{I}{\{ k^m_n\}}.
\end{equation}
Here $R_\text{p}$ is the radius of the tidally deformed body. The tidal forcing frequency is defined as
\begin{equation}\label{eq:forcing_freq}
    \sigma^s_m = m\Omega - s n_\text{orb}.
\end{equation}
In the considered coplanar setting, the ($n,m$) harmonic and $s$ Fourier component of the gravitational potential \citep[e.g.][]{kaula1964}
\begin{equation}
    U^\text{T} = \Re{ \left\{ \sum^\infty_{s=-\infty} \sum^\infty_{n=2} \sum^n_{m=-n} U^{\text{T}; s}_{n,m} P^m_n \exp{i[\sigma^s_m t + m \lambda]} \right\} }
\end{equation}
 is given
\begin{equation}
    U^{\text{T}; s}_{n,m} = \frac{GM'}{a} \left( \frac{R_\text{p}}{a} \right)^n A_{n,m,s}(e).
\end{equation}
Here we made use of the set of normalized associated Legendre functions $P^m_n$ (Appendix~\ref{sec:legendre_fn}) and the dimensionless functions
\begin{align}
    A_{n,m,s}(e) =& \sqrt{\frac{4\pi}{2n+1}\frac{(n-m)!}{(n+m)!}} P_n^m(0) X_s^{-(n+1),m}(e).
\end{align}
We use the Hansen expansion \citep{Hughes1981-wr, 2005CeMDA..91..351L}
\begin{equation}
    \left(\frac{d}{a}\right)^{-(n+1)} e^{im\nu} = \sum_{s=-\infty}^{\infty} X_s^{-(n+1),m}(e)\,e^{isM},
\end{equation}
where $d$ is the instantaneous orbital separation and $\nu$ and $M$ are the true and mean anomalies, respectively. We only consider the degree $n=2$ quadrupole harmonic, as it is the dominant contribution for systems where $R_\text{P} \ll a$. For each $m$, we retain the range of Fourier orders $s$ spanned by the Hansen coefficients satisfying $|X_s^{-3,m}(e)|\geq 10^{-3}$.

For each independent tidal harmonic, we scale the volumetric heating profile for unit tidal potential (Appendix~\ref{sec:glob_heating_dist}) by the squared forcing amplitude. We sum the profiles and divide by the local density to obtain the heating rate per unit mass $H(r)$ [W\,kg$^{-1}$] used in the mantle energy balance \citep[Eq.~3]{lichtenberg2026superearthinteriorsshrink10}.

\subsection{Orbital Evolution}\label{sec:orbit}

\begin{figure}[t!]
\centering
\begin{tikzpicture}[>=Latex, every node/.style={font=\small}]

\coordinate (Earth) at (0,0);
\coordinate (SunDir) at (-4.5,0);
\coordinate (Peri)   at (0.9,1.5588);
\coordinate (EllC)   at (-0.6,-1.0392);

\draw[dashed] (Earth) -- (SunDir);
\node[below] at (-1.9,0) {$\lambda_\odot$};

\draw[thick] (Earth) -- (Peri);
\node[right=1pt] at (60:0.65) {$\varpi$};

\draw[densely dotted] (60:1.0) arc (60:180:1.0);
\node at (120:1.25) {$\phi_\mathrm{ev}$};

\begin{scope}[shift={(EllC)}, rotate=60]
  \draw (-41.41:3 and 2.7495) arc (-41.41:97.18:3 and 2.7495);
\end{scope}

\draw (Earth) circle (0.42);
\draw (-0.42,0) -- (0.42,0);
\draw (0,-0.42) -- (0,0.42);
\draw[->, thick] (0.58,0) arc (0:290:0.58);
\node at (0.55,-0.52) {$\Omega_\oplus$};

\draw[fill=white] (Peri) circle (0.16);
\begin{scope}[shift={(Peri)}] \draw[->, thick] (0.30,0) arc (0:290:0.30); \end{scope}
\node[right=10pt] at (Peri) {$\Omega_{\mathrm{m}}$};
\node[] at (Peri) {$\mathrm{m}$};

\coordinate (NStart) at ($(Peri)+0.34*(-0.8660,0.5)$);
\coordinate (NEnd)   at ($(Peri)+0.80*(-0.8660,0.5)$);
\draw[->, thick] (NStart) -- (NEnd);
\node[above=1pt of NEnd] {$n_\text{orb}$};

\begin{scope}[shift={(SunDir)}]
  \draw (0,0) circle (0.5);
  \filldraw (0,0) circle (0.07);
\end{scope}

\node[above left=1pt and 1pt] at (-0.6,1.3) {$a,\,e$};

\end{tikzpicture}
\caption{Coplanar Earth--Moon--Sun geometry underlying the secular tide and evection equations. Earth ($\oplus$) sits at the occupied focus of the Moon's (m) Keplerian ellipse; $\varpi$ and $\lambda_\odot$ denote the periapse and solar longitudes from a common inertial reference, so that $\phi_\mathrm{ev} \equiv \varpi-\lambda_\odot$ is the angle shown directly between the two rays. $\Omega_\oplus$, $\Omega_\mathrm{m}$, and $n$ mark the spin and orbital motion.}
\label{fig:evection_geometry}
\end{figure}
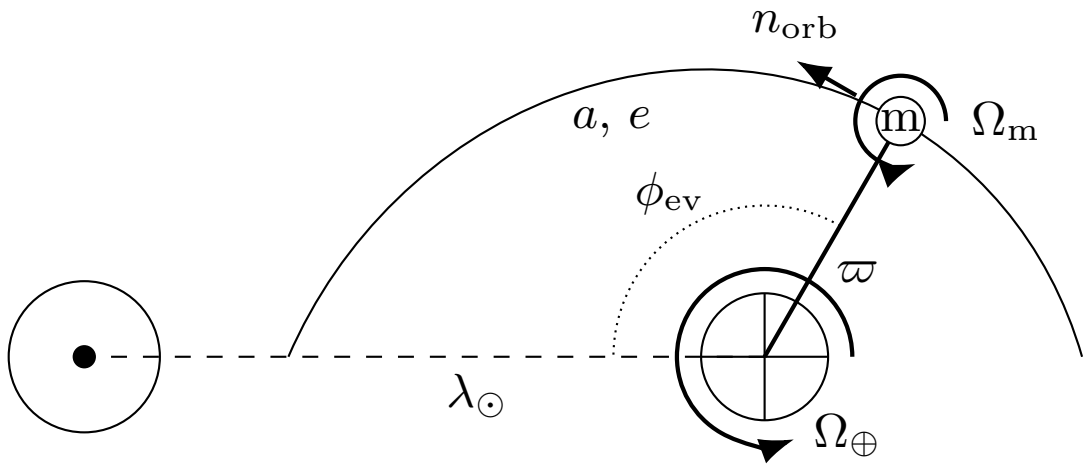

We apply this to the Earth–Moon–Sun system, with Earth and lunar masses $M_\oplus$ and $M_\mathrm{m}$. The spin rates of the Earth and Moon are denoted by $\Omega_{\oplus}$ and $\Omega_\mathrm{m}$, respectively, and their principal moments of inertia by $C_{\oplus}$ and $C_\mathrm{m}$. The evection angle is defined as:
\begin{equation}\label{eq:evec_angle}
\phi_\mathrm{ev} \equiv \varpi - \lambda_{\odot}
\end{equation}
where $\varpi$ is the lunar longitude of periapse and $\lambda_{\odot}$ is the solar longitude as seen from the Earth \citep{rufu2019}. The solar mean motion is $n_{\odot}$. Figure~\ref{fig:evection_geometry} provides a schematic overview of the system and the variables used to describe its different components. 

For each deformed body $j$ of mass $M_j$ and radius $R_j$, where $j\in\{\oplus,\mathrm{m}\}$, let $l$ denote its companion. Equation~\eqref{eq:forcing_freq} gives the quadrupolar forcing frequencies $\sigma_{m,j}^{s}=m\Omega_j-s n_\text{orb}$ for $m=0,2$. We denote the conservative and dissipative parts of the response by
\begin{align}
    \mathcal A_{j,m,s} &= \mathfrak{R}[k_{2,j}(\sigma_{m,j}^{s})],\\
    \mathcal K_{j,m,s} &= -\mathfrak{I}[k_{2,j}(\sigma_{m,j}^{s})].
\end{align}
We define the scaled dimensional factors
\begin{equation}
    \mathcal{E}_{j} \equiv n_\text{orb} \left(\frac{M_{l}}{M_{j}}\right) \left(\frac{R_{j}}{a}\right)^{5},
    \qquad 
    \mathcal{I}_{j} \equiv \frac{G M_{l}^{2} R_{j}^{5}}{a^{6}}.
\end{equation}

We recast the planar quadrupolar tidal equations of \citet{Correia2022-yx} in terms of the harmonic weights $W_{m,s}=w_m[X_s^{-3,m}(e)]^2$, with $w_0=1$ and $w_2=3$. The three dissipative rates involve $W_{m,s}$ directly. In the conservative apsidal precession rate, the products of Hansen coefficients in their Eq.~(130) combine exactly into a single term proportional to $\partial W_{m,s}/\partial e$ for each harmonic. With $q=\sqrt{1-e^2}$, summing over $m=0,2$ and all integers $s$ gives
\begin{align}
    \left.\dot\Omega_j\right|_{\mathrm{tide}} &= -\frac{\mathcal I_j}{4C_j} \sum_{m,s}m\,\mathcal K_{j,m,s}W_{m,s},\\
    \dot e_j &= \frac{\mathcal E_j q}{4e} \sum_{m,s}(sq-m)\mathcal K_{j,m,s}W_{m,s},\\
    \frac{\dot a_j}{a} &= \frac{\mathcal E_j}{2} \sum_{m,s}s\,\mathcal K_{j,m,s}W_{m,s},\\
    \dot\varpi_{j,\mathrm{tide}} &= \frac{\mathcal E_j q}{8e} \sum_{m,s}\mathcal A_{j,m,s}\frac{\partial W_{m,s}}{\partial e}.
\end{align}
Here $\dot a_j$ and $\dot e_j$ are the contributions from tides raised on body $j$ to the evolution of the Earth--Moon orbit. The eccentricity derivative is taken at fixed $m$ and $s$. The spin equation gives the tidal contribution at the instantaneous
moment of inertia $C_j$.

Following \citet{rufu2019}, the solar perturbation contributes
\begin{equation}
    \dot e_{\mathrm{res}} = \frac{15}{4}\frac{n_\odot^2}{n_\text{orb}}\,e q\sin(2\phi_\mathrm{ev}).
\end{equation}
Since $n_\odot=\dot\lambda_\odot$, the evection angle evolves with the total apsidal precession rate,
\begin{align}
    \dot\phi_\mathrm{ev} &= \dot\varpi-n_\odot,\\
    \dot\varpi &= \dot\varpi_{J_2}+\sum_j\dot\varpi_{j,\mathrm{tide}} +\frac{3n_\odot^2 q}{4n_\text{orb}}(1+5\cos 2\phi_\mathrm{ev}).
\end{align}
Earth's rotational flattening contributes the apsidal precession rate
\begin{equation}
    \dot{\varpi}_{J_{2}} = \frac{3}{2} J_{2} n_\text{orb} \left(\frac{R_{\oplus}}{a}\right)^{2} \frac{1}{(1-e^{2})^{2}},
\end{equation}
with
\begin{equation}
    J_{2} = J_{*} \left(\frac{\Omega_{\oplus}}{\Omega_{b}}\right)^{2}, \quad \Omega_{b} \equiv \sqrt{\frac{G M_{\oplus}}{R_{\oplus}^{3}}},
\end{equation}
where $J_2$ is Earth's dimensionless rotational quadrupole coefficient, $\Omega_b$ is Earth's dynamical frequency, and $J_*=0.315$ is the adopted structural constant. The total orbital rates are
\begin{align}
    \dot a &= \dot a_\oplus+\dot a_\mathrm{m},\\
    \dot e &= \dot e_\oplus+\dot e_\mathrm{m}+\dot e_{\mathrm{res}}.
\end{align}
The Earth--Moon angular momentum is
\begin{equation}
    L_{\mathrm{tot}} = C_\oplus\Omega_\oplus+C_\mathrm{m}\Omega_\mathrm{m}+\beta n_\text{orb} a^2 q,
\end{equation}
where $\beta=M_\oplus M_\mathrm{m}/(M_\oplus+M_\mathrm{m})$ is the reduced mass.

Because the solar terms are $\pi$-periodic in $\phi_\mathrm{ev}$, we sample ten equally spaced initial angles in $[0,\pi)$ for each set of parameters. We estimate the capture probability as the fraction of these runs that satisfy the libration criterion in Section~\ref{sec:evec}.

\subsection{Simulation setup}\label{sec:cases}

The Earth orbits the Sun at 1.0\,AU. Stellar evolution follows \texttt{MORS} \citep{johnstone2021} with the luminosity and radius tracks of \citet{Spada_2013}, and the stellar spectrum is derived from the present-day solar spectrum \citep{gueymard_suns_2004} at an age of 4.567\,Gyr. The globally averaged instellation is represented by a single column with a fixed zenith angle of $48.19^\circ$ and a scale factor of 0.375 \citep{hulstrom1985spectral, cronin_zenith_2014}. The initial length of day is 3.78\,h, so that the Earth--Moon system starts with the present-day angular momentum, $3.44\times10^{34}$\,kg\,m$^2$\,s$^{-1}$. The Moon starts just outside the Roche limit, at $3.5\,R_\oplus$ \citep{canup2004dynamics}, tidally locked, since its spin synchronizes much faster than the evection timescale. The initial lunar eccentricity is 0.055 without solar perturbation and is varied between 0.05 and 0.25 with it. This follows naturally from our assumption that the Moon was initially (partly) molten, and hence early-on lunar tides rapidly circularize the orbit, after which the outward migration is controlled by the terrestrial tide while the eccentricity remains small.

Since the interior of the Moon is not explicitly modeled within this framework, we instead assume a range of uniform interiors comprising three main layers: the iron core ($\rho = 7822$\,kg\,m$^{-3}$), the solid rocky mantle ($\eta = 10^{22}$\,Pa\,s, $\mu = 6.6\times10^{10}$\,Pa, $\rho = 3500$\,kg\,m$^{-3}$), and a fluid magma ocean ($\eta = 10^{2}$\,Pa\,s, $\rho = 3500$\,kg\,m$^{-3}$). The lunar core radius is fixed at 480\,km, of an outer radius of 1650\,km \citep[cf.][]{viswanathan2019}, while the global melt fraction, $\phi_\mathrm{m}$, is varied between 0.2, 0.4, 0.6, 0.8, 1.0 across the simulations to probe the sensitivity of the lunar tidal response at different stages during its evolution. We discuss this assumption in light of detailed studies that evolve the lunar interior evolution, see Section~\ref{sec:lunar_sol}. The lunar moment of inertia is that of a uniform sphere, $C_\mathrm{m} = 0.4 M_\mathrm{m} R_\mathrm{m}^2$, whereas the terrestrial one, $C_\oplus = \frac{8\pi}{3}\int_0^R \rho(r)\,r^4\,dr$, is updated as the mantle evolves.

The fluid response depends on $\sigma_\text{R}$. We test $\sigma_\text{R} \in \{10^{-4}, 10^{-3}, 10^{-2}, 10^{-1}\}$\,s$^{-1}$, i.e.\ wave damping times from about three hours to ten seconds. On the lower end of this range the analytical solution diverges from the full fluid dynamical treatment, since here $\sigma_\text{R}$ approaches the typical rotational velocity of the planet, and the Coriolis effects are no longer expected to be negligible \citep{farhat2025tides}. The assumed drag rate is kept consistent between the Earth and the Moon. The fluid core (Eq.~\ref{eq:IC_inertial_liquid}) has a bulk modulus $K_C \approx 10^{12}$\,Pa \citep{1981PEPI...25..297D}.

\begin{figure*}[htbp]
    \centering
    \includegraphics[width=1\linewidth]{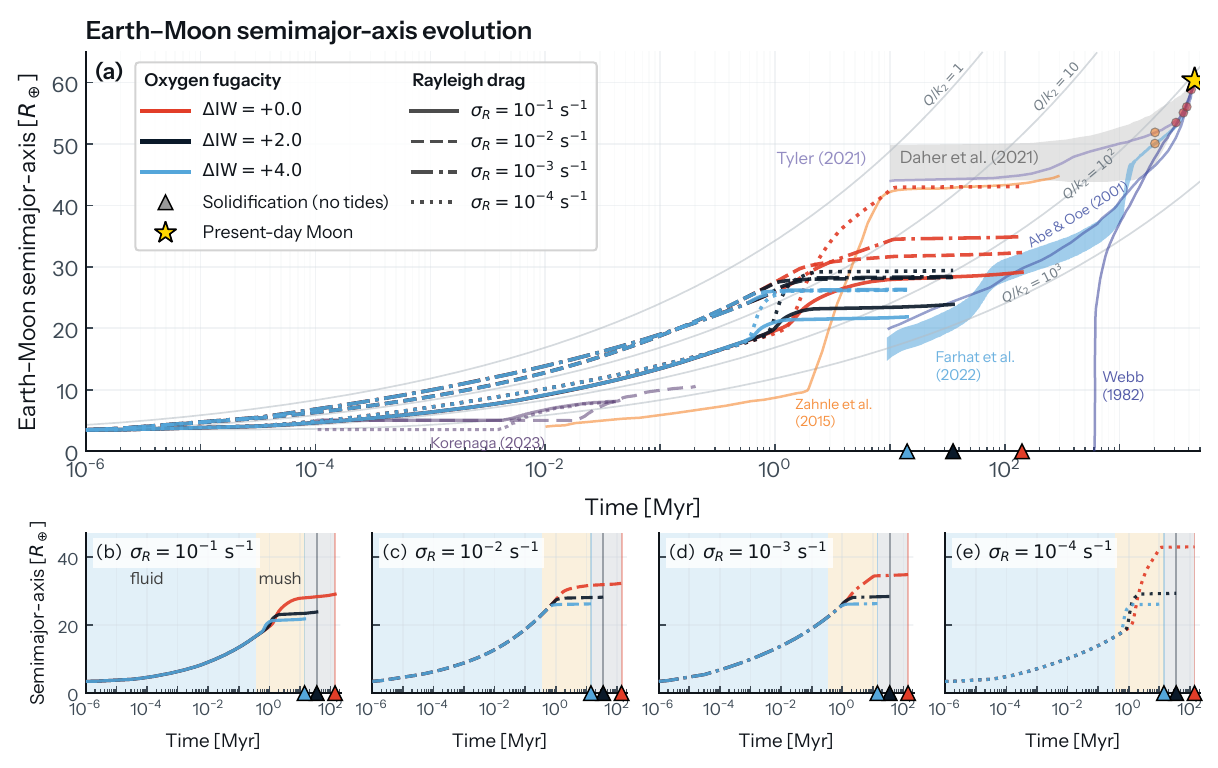}
    \caption{Evolution of the lunar semimajor axis around the Earth. Results are shown for varying oxygen fugacities, indicated by the red, black and blue lines, and for varying Rayleigh drag coefficients, indicated by the line styles. The lunar orbit is initiated around the Roche limit at $a_0 = 3.5 R_\oplus$. Panel (a) shows how the results from this study compare to constant $Q/k_2$ curves and previous model predictions \citep{ZAHNLE201574, KORENAGA2023115564, Daher2021, abe2001tidal, farhat2022resonant, Webb1982-ez, Tyler_2021}. Panels (b, c, d, e) show the evolutionary tracks in isolation, highlighting the rapid migration in the fluid phase and again in the mush phase (see main text).}
    \label{fig:sma_earth_moon}
\end{figure*}

The oxidation state of the Hadean mantle is poorly constrained, with early reducing conditions often assumed, but geochemical evidence points to a relatively oxidized upper mantle by $\sim 4.35$\,Ga \citep{FrostMcCammon2008, Schaefer2017, 2019E&PSL.52615770P, Trail2011}. We therefore vary the oxygen fugacity from $\Delta\mathrm{IW} = 0$ to $+4$ and hold it constant in each run, which presents another bound on the degassing properties of the mantle and feedback with the atmosphere. In reality, processes such as core formation \citep{Deguen2014}, iron disproportionation \citep{Schaefer2024} and hydrogen escape \citep{catling2020archean} would raise it with time. We adopt the bulk silicate Earth volatile inventory of \citet[their Tables~1 and 2]{Krijt2023-st}: $5.6 \times 10^{20}$\,kg H, $3.1 \times 10^{21}$\,kg C, $3.7 \times 10^{19}$\,kg N and $1 \times 10^{21}$\,kg S. We neglect volatile partitioning into the crystallizing solid and atmospheric escape, to focus our results on tidal-geodynamical-atmospheric feedbacks. 

We run two sets of simulations. The main grid combines $\Delta\mathrm{IW} \in \{0, +2, +4\}$ with $\log_{10}\sigma_\mathrm{R} \in \{-4, -3, -2, -1\}$ (12 runs) without solar perturbation, with $\phi_\mathrm{m} = 0.6$. Three further runs without tides or orbital evolution, one per $f$O$_2$, serve as baselines. Other lunar melt fractions are equally plausible, but gave no substantial difference. The evection grid adds the solar perturbation and varies the initial lunar eccentricity and $\phi_\mathrm{m}$. All runs start from the fully molten state of Section~\ref{sec:models_proteus} and stop when the mantle solidifies or after 1\,Gyr.

\section{Results}\label{sec:results}

In all simulations without solar perturbations (i.e., ignoring evection), lunar recession proceeds in three stages as Earth's mantle cools and crystallizes  (see Fig.~\ref{fig:sma_earth_moon}). While the mantle is largely molten, the tide is carried by the fluid magma ocean and its strength is set by the Rayleigh drag. Rapid recession throughout this stage leaves the Moon between 16 and 25\,R$_\oplus$. As the mantle crystallizes into a mush ($\phi \approx 0.55$ to $0.38$), it passes through its Maxwell relaxation peak and the Moon migrates rapidly a second time, which largely erases the differences built up in the molten stage. How far the Moon gets is set by how long the mantle stays in this mush window, and therefore by the atmosphere through which the interior cools. The mantle spends $3.3$ to $3.5$\,Myr in the mush window under the CO-dominated atmospheres at IW+0, compared with $0.57$ to $0.63$\,Myr at IW+4. After this phase, the lunar semimajor axis ranges from $28$ to $40\,R_\oplus$ in the IW+0 runs and from $21$ to $29\,R_\oplus$ in the IW+2 and IW+4 runs. As the mantle stiffens further, tidal dissipation weakens and lunar recession slows. Overall, tides delay mantle crystallization only by 3 to 8\%.

We first trace the fluid stage (Section~\ref{sec:sma_evo}) then show how the Maxwell peak drives the second episode of rapid recession (Section~\ref{sec:mush_phase}). We then examine where tidal energy is dissipated within the mantle (Section~\ref{sec:channels}) and how atmospheric composition and tidal heating affect mantle cooling (Section~\ref{sec:atm_tides}). Finally, we include solar orbital perturbations to quantify the probability of capture into evection and the associated angular momentum transfer (Section~\ref{sec:evec}).

\subsection{Lunar recession around a fluid Earth}\label{sec:sma_evo}

Figure~\ref{fig:sma_earth_moon}(a) shows the semimajor axis evolution. In the fluid stage, recession is fastest at intermediate drag ($\log_{10} \sigma_\mathrm{R} \in \{-2, -3\}$) where the response is well approximated by the curve with $Q/k_2 \approx 4$. The strongest and weaker drag cases ($\log_{10} \sigma_\mathrm{R} \in \{-1, -4\}$) are close to the curve  with $Q/k_2 \approx 40$, comparable to the present-day value for Earth set by water ocean tides \citep{Murray_Dermott_2000}. The difference arises because the relaxation peak of the fluid layer sits at $\sigma_\text{RM} \approx (1 - \xi_n) \sigma_n^2/\sigma_\text{R}$, so that, at a fixed forcing frequency, the dissipation is strongest at an intermediate $\sigma_\text{R}$; weaker drag dissipates little energy for a given flow speed, and strong drag suppresses the tidal flow itself.

The lunar distances at the end of the fluid phase agree well with those found by \citet{farhat2025tides}. Their model does not include mush dissipation, so in our runs the Moon migrates further during the subsequent partially molten phase of the mantle.

\subsection{Mush-phase dissipation}\label{sec:mush_phase}

\begin{figure}[tb]
    \centering
    \includegraphics[width=\linewidth]{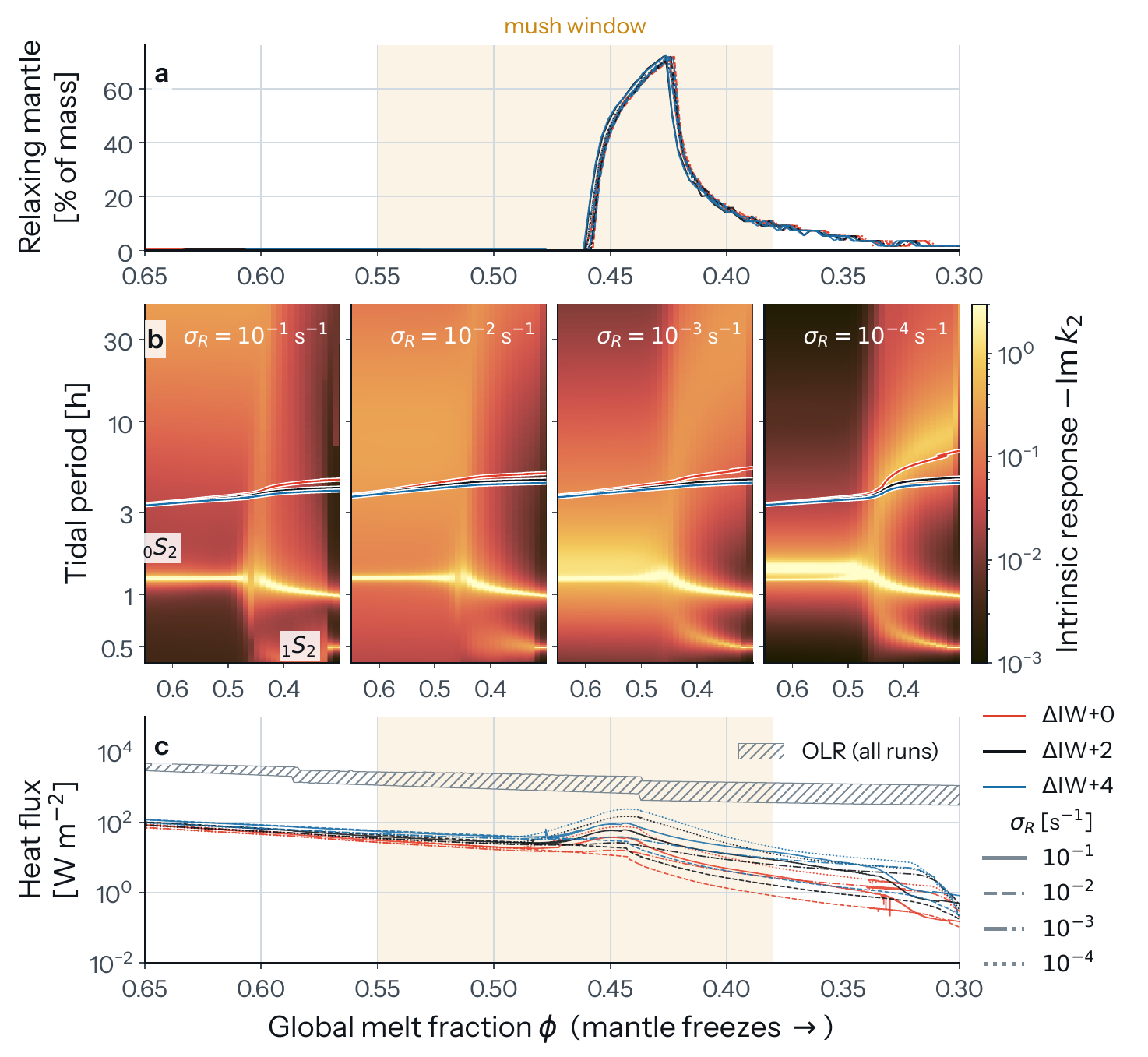}
    \caption{The relaxation peak of the crystallising mantle, against global melt fraction $\phi$. The shaded band is the mush window, $\phi = 0.55$ to $0.38$. 
    (a)~Mass fraction of the mantle with a Maxwell time within a factor of ten of the inverse forcing frequency ($0.1 < \sigma\eta/\mu < 10$), for all runs. (b)~Intrinsic tidal response $-\mathfrak{I}[k_2]$ against tidal period $P = 2\pi/\sigma$ for the IW+2 interior, one panel per $\sigma_\mathrm{R}$. The lines give the semidiurnal forcing period of the runs with that $\sigma_\mathrm{R}$, coloured by oxygen fugacity. (c)~Tidal heat flux of all runs, and the outgoing longwave radiation (OLR, hatched band spanning all runs).}
    \label{fig:relaxation_window}
\end{figure}

The Moon undergoes a second phase of rapid migration once the mantle is partially molten, at global melt fractions of $\phi \approx 0.55$ to $0.38$ (Figure~\ref{fig:sma_earth_moon}a). Figure~\ref{fig:relaxation_window} shows how tides shape the orbital evolution, against the global melt fraction. Panel~(b) gives the dissipative tidal response $-\mathfrak{I}[k_2]$ of the IW+2 mantle as a function of melt fraction and tidal period with the forcing period of individual runs overlaid. The response is dominated by one broad relaxation band: the Maxwell relaxation of the crystallizing mantle. 

Figure~\ref{fig:relaxation_window}(a) shows the fraction of mantle mass whose Maxwell time $\tau_\text{M}=\eta/\mu$ lies within a factor of ten of $1/\sigma$, $0.1 < \sigma\tau_\text{M} < 10$. This fraction rises from zero for $\phi \gtrsim 0.46$ to a maximum of 72\,\% for $\phi \approx 0.42$. It exceeds half its maximum between $\phi = 0.45$ and $0.42$, then drops quickly as the deep mantle becomes elastic on tidal timescales. The maximum coincides with the peak of $-\mathfrak{I}[k_2]$ at the forcing period, linking the rapid recession in the mushy stage to the Maxwell relaxation across much of the mantle. Runs with $\sigma_\mathrm{R} = 10^{-4}$\,s$^{-1}$ gain 45--65\,\% of their total migration after $\phi = 0.55$, compared with 13--21\,\% for $\sigma_\mathrm{R} = 10^{-2}$\,s$^{-1}$. 

Panel~(b) also shows sharp resonances at periods of $1$\,h or less, below the $2.5$--$7.1$\,h semidiurnal forcing range in the simulations without solar orbital perturbations. As the mantle stiffens, one of the two strongest peaks shifts from $1.00$\,h at $\phi=0.33$ to $0.87$\,h at $\phi=0.06$, and the other shifts from $0.52$ to $0.41$\,h. Near full solidification, their periods of $52$ and $25$\,min are close to those of the present Earth's fundamental and first-overtone degree-2 spheroidal modes, ${}_0\mathrm{S}_2$ ($54$\,min) and ${}_1\mathrm{S}_2$ ($25$\,min) \citep{1981PEPI...25..297D}. This correspondence suggests that the peaks are global free oscillations of the self-gravitating body.

As the mantle continues to solidify, more volatiles outgas into the atmosphere, and greenhouse blanketing slows mantle cooling.  The mantle reaches $\phi \approx 0.55$ after about $0.35$\,Myr at IW+4, $0.47$\,Myr at IW+2, and $0.62$\,Myr at IW+0. The corresponding times spent in the mush window are $0.57$--$0.63$\,Myr, $1.0$--$1.1$\,Myr, and $3.3$--$3.5$\,Myr, respectively. A detailed analysis of the evolution of the atmospheric composition follows in Section~\ref{sec:atm_tides}. 

\begin{figure*}[tbp]
    \centering
    \includegraphics[width=1\linewidth]{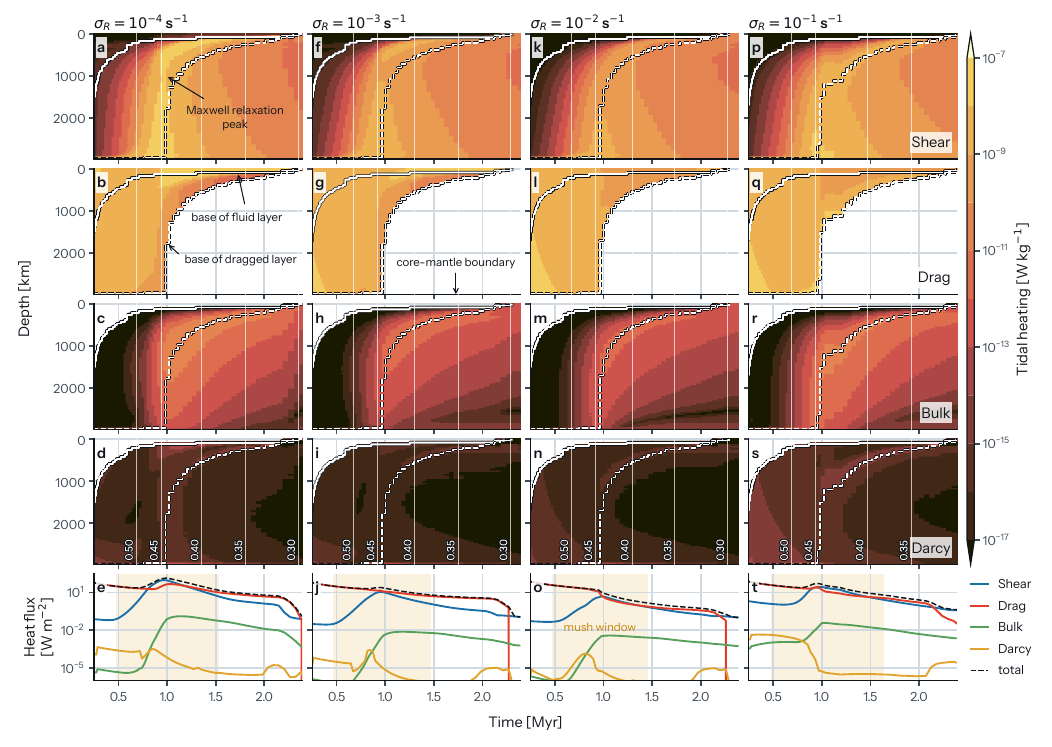}
    \caption{Tidal heating per unit mass against depth and time for the four dissipation channels, for the $\Delta$IW+2 runs with $\sigma_\mathrm{R} = 10^{-4}$ to $10^{-1}$\,s$^{-1}$ (columns). The upper four rows show radial shear, drag, bulk, and Darcy dissipation profiles in time. Solid line: base of the fluid layer; dashed line: base of the layer in which drag acts. Thin vertical lines mark the global melt fraction $\phi$, labelled in the Darcy row. The bottom row shows the depth-integrated heat flux of each channel and the total. The shaded band is the mush window ($\phi = 0.55$ to $0.38$).}
    \label{fig:radial_channels}
\end{figure*}

\subsection{Localization of the dissipation}\label{sec:channels}

\texttt{Obliqua} splits the tidal heating into viscoelastic shear, bulk (compressional) dissipation, Darcy flow of the melt, and Rayleigh drag. Figure~\ref{fig:radial_channels} shows where each channel deposits heat in the mantle for the IW+2 runs. Bulk and Darcy dissipation stay below 0.6\,\% of the total, so the evolution is set by the competition between shear and drag. 

In the fluid phase ($\phi > 0.55$) drag carries 94--100\,\% of the tidal heat, distributed over the whole column (Fig.~\ref{fig:radial_channels}b, g, l, q). The shear heating contribution rises as the mantle enters the mush window, appearing first near the core--mantle boundary, dominating the column at $\phi \approx 0.45$, and then contracting upward ahead of the base of the dragged layer to 200--400\,km depth by $\phi \approx 0.35$ (Fig.~\ref{fig:radial_channels}a). We attribute this upward sweep to bottom-up crystallisation, which brings the deep mantle into the relaxation window first. 
Shear heating is negligible in the fluid layer, where the low viscosity carries little shear stress, and is low and nearly uniform in the solid that the front leaves behind, which responds almost elastically.

Interestingly, the imposed drag does not add dissipation on the Maxwell relaxation peak, rather it lowers dissipation. The drag acts on the tangential motion in regions where the loss modulus of the mush exceeds its storage modulus. At $\phi = 0.42$ this region extends to about 800\,km depth and overlaps the layer at 240--360\,km depth that carries most of the shear heating. A stronger drag resists the tangential motion, which lowers the strain amplitude in the relaxing layer and with it the shear heating. Together with the $a^{-6}$ dependence of the tidal power on the distance the Moon reached during the fluid phase, this gives peak shear heat fluxes of 110\,W\,m$^{-2}$ for $\sigma_\mathrm{R} = 10^{-4}$\,s$^{-1}$, against 6\,W\,m$^{-2}$ for $10^{-2}$\,s$^{-1}$ (Fig.~\ref{fig:radial_channels}e, o). Drag therefore acts in two distinct ways. In the fluid phase, drag dominates tidal dissipation and helps set the orbit at the onset of the mush window. Within the latter, it determines how much of the relaxation peak survives.

\begin{figure*}[tb]
    \centering
    \includegraphics[width=1\linewidth]{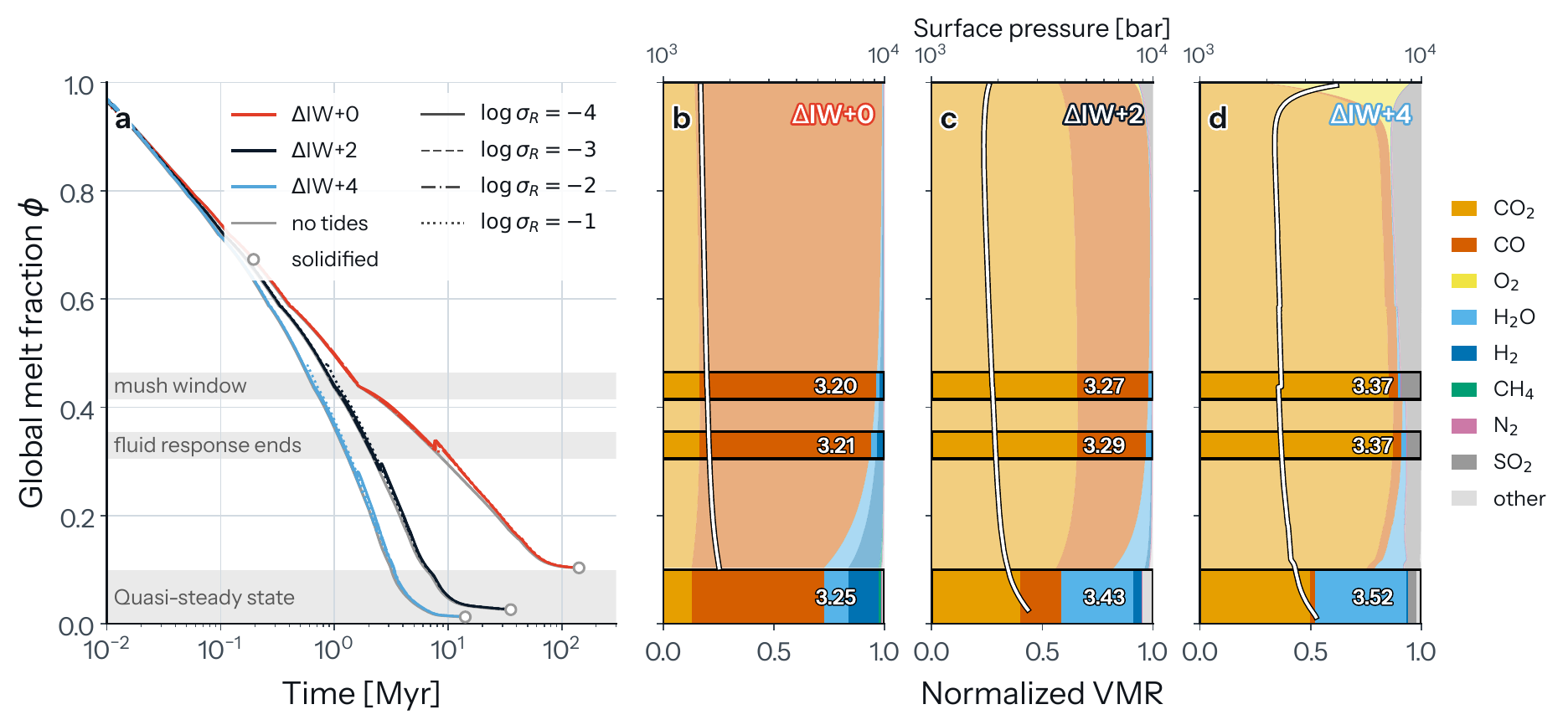}
    \caption{Global melt fraction $\phi$ against time for all runs (colour: IW; line style: $\log_{10} \sigma_\mathrm{R}$ in s$^{-1}$; black: no tides or orbital evolution). Grey bands mark the mush window, the end of the fluid response, and the quasi-steady (solidified) state. (b--d) Normalized VMR of the baseline atmospheres against $\phi$ for IW+0, +2 and +4, with the surface pressure as a white line (top axis). Strips show the composition at the three stages, labelled with $\log_{10}$ of the surface pressure in bar.}
    \label{fig:melt_atm_vmr}
\end{figure*}

\subsection{Atmospheric composition and solidification}\label{sec:atm_tides}

During the fluid phase, lunar migration depends mainly on Rayleigh drag. During the mush phase, atmospheric cooling largely determines how long the mantle spends near the Maxwell relaxation peak and how far the Moon recedes. Here we compare how long each stage lasts under different atmospheric compositions and ask how much tidal heating delays cooling. 

Figure~\ref{fig:melt_atm_vmr}(a) shows the melt fraction against time for all runs. Panels (b--d) show the composition of the atmosphere as a function of melt fraction. All runs follow a common evolution path until $\phi \approx 0.7$ at about 0.15\,Myr, after which they separate by oxygen fugacity. The mush window opens ($\phi \approx 0.55$) after $\sim 0.35$, 0.47 and 0.62\,Myr at IW+4, +2 and +0, and the Earth spends 0.57 to 0.63, 1.0 to 1.1 and 3.3 to 3.5\,Myr in it. For IW+4, +2 and +0, the mantle reaches $\phi \approx 0.44$, near the peak in tidal heating, after 0.65--0.70, 0.98--1.1 and 1.6--1.7\,Myr, respectively. The fluid response terminates at $\phi \approx 0.33$ after 1.2--1.3, 1.9--2.1 and 6.9--7.2\,Myr in the same order. The melt fraction levels off in a quasi-steady state after about 14\,Myr at IW+4, 35.5\,Myr at IW+2, and 140\,Myr at IW+0. At IW+0, the residual melt fraction is $\phi \approx 0.10$. The melt fraction changes about one to two orders of magnitude more slowly at $\phi \approx 0.3$ than at $\phi \approx 0.8$ in all cases, so the dissipative stages occur during increasingly slow parts of the cooling.

Tidal heating could prolong the magma ocean phase if it were comparable to the heat the interior loses through the atmosphere. We find that the tidal heat flux exceeds the net atmospheric flux $F_\mathrm{atm}$ only during the first 30 to 110\,yr, when the Moon is still close-in and the tidal potential is large. In the mush window ($0.55 > \phi > 0.38$) the median ratio of tidal heat flux to $F_\mathrm{atm}$  ranges from 1.5\% to 8\% across runs. The largest values occur for $\sigma_\mathrm{R} = 10^{-4}$\,s$^{-1}$, with maxima of 17 to 37\%, against 2 to 15\% for the other drag coefficients. After the fluid response has ended the median share drops to 0.01 to 0.2\%.  Unlike the oxygen fugacity, tidal heating does not control how long the planet stays partially molten. Tides delay reaching $\phi = 0.05$ by 0.12 to 0.48\,Myr (3 to 5\%) at IW+2 and +4, and delay reaching $\phi = 0.19$ by 2.0 to 2.4\,Myr (7 to 8\%) at IW+0. Without tides, $\phi = 0.19$ is reached after 2.2, 3.9 and 30\,Myr at IW+4, +2 and +0. In contrast, $f$O$_2$ changes the crystallization timescale by more than an order of magnitude.

The surface temperature at a given melt fraction is nearly independent of the oxygen fugacity: $T_\mathrm{surf} \approx 2.0\times 10^{3}$\,K at $\phi = 0.5$ and $1.9\times 10^{3}$\,K at $\phi = 0.35$ for all three redox states. The outgoing longwave radiation (OLR) at the same $\phi$, however, differs strongly: 0.90, 1.5 and $2.4\times 10^{3}$\,W\,m$^{-2}$ at $\phi = 0.5$ and 0.34, 0.81 and $1.3\times 10^{3}$\,W\,m$^{-2}$ at $\phi = 0.35$ for IW+0, +2 and +4, respectively. The net atmospheric flux at $\phi = 0.35$ is 89, 560 and 1020\,W\,m$^{-2}$, so the interior loses heat 11 times faster at IW+4 than at IW+0, although the OLR differs only by a factor of 3.7. 

The IW+0 atmosphere is about 80\% CO with 16\% CO$_2$, whereas the IW+2 and +4 atmospheres contain 66\% and 87\% CO$_2$ and less CO. Removing one gas at a time from these atmospheres shows that CO and H$_2$ are nearly transparent (OLR change $<1$\%), whereas H$_2$O and CO$_2$ dominate the opacity, and that the lower OLR at IW+0 comes about equally from its 0.03\% CH$_4$ and its colder upper atmosphere. The surface pressure $P_\mathrm{surf}$ differs little between the cases, with $\log_{10}(P_\mathrm{surf}/\mathrm{bar})$ between about 3.2 and 3.4 at the stages marked in Fig.~\ref{fig:melt_atm_vmr}(b--d). Between $\phi = 0.75$ and 0.4, which includes the Maxwell peak, the baselines take 2.9, 1.2 and 0.75\,Myr at IW+0, +2 and +4, and the tide runs differ from these by at most 11\% across the Rayleigh drags. At the same tidal forcing, the more reduced atmosphere therefore keeps the mantle in the partially molten states in which its tidal response is strongest.

At $\phi \le 0.05$, the atmospheres of IW+2 and +4 consist of CO$_2$ and H$_2$O (40\% CO$_2$, 19\% CO, 33\% H$_2$O at IW+2; 50\% CO$_2$, 42\% H$_2$O at IW+4), with surface pressures of $2.7$ and $3.3\times 10^{3}$\,bar, respectively. The water fraction rises from 1--3\% at the earlier stages as the melt that holds volatiles solidifies, so the largest compositional change occurs during the last few per cent of melt.

How far the Moon migrates after the Maxwell relaxation peak depends on how the migration timescale $\tau_a = a/\dot a$ compares with the cooling timescale $\tau_\phi = \phi/|\dot\phi|$. While the atmosphere predominantly sets $\tau_\phi$, the tidal response of the Earth sets $\tau_a$. For smaller assumed $\sigma_\text{R}$, the tidal response of the shallow fluid magma ocean becomes stronger and more concentrated around the fluid relaxation frequency $ \sigma_\text{RM}$. As the planet solidifies and the magma ocean depth decreases, $\sigma_\text{RM}$ decreases. While the Moon migrates outward and the Earth spins down, the tidal forcing frequencies $\sigma^s_m$ also decrease. Once the forcing is near the fluid relaxation peak, similar rates of change can keep the two frequencies close and sustain dissipation through shear and drag (Fig.~\ref{fig:radial_channels}).

Only in the weak-drag IW+0 run ($\sigma_\mathrm{R} = 10^{-4}$\,s$^{-1}$) do $\tau_a$ and $\tau_\phi$ remain nearly equal after the Maxwell peak. At $\phi = 0.36$, both are about 21\,Myr, compared with 14\,Myr for $\tau_a$ and 3.4\,Myr for $\tau_\phi$ at IW+2. The forcing period then stays near the dissipative peak in the intrinsic tidal response while the slowly cooling mantle crosses it (Fig.~\ref{fig:relaxation_window}b). Consequently, this run reaches the furthest, to roughly 40\,R$_\oplus$ by the time the fluid response ends, even though its fluid-phase response was weak ($Q/k_2 \approx 40$). In the stronger-drag runs, the forcing frequency evolves more slowly and the fluid relaxation peak sweeps past it (Fig.~\ref{fig:relaxation_window}b). A constant-$Q$ tidal model cannot capture this behaviour.

\begin{figure*}[tb]
    \centering
    \includegraphics[width=1\linewidth]{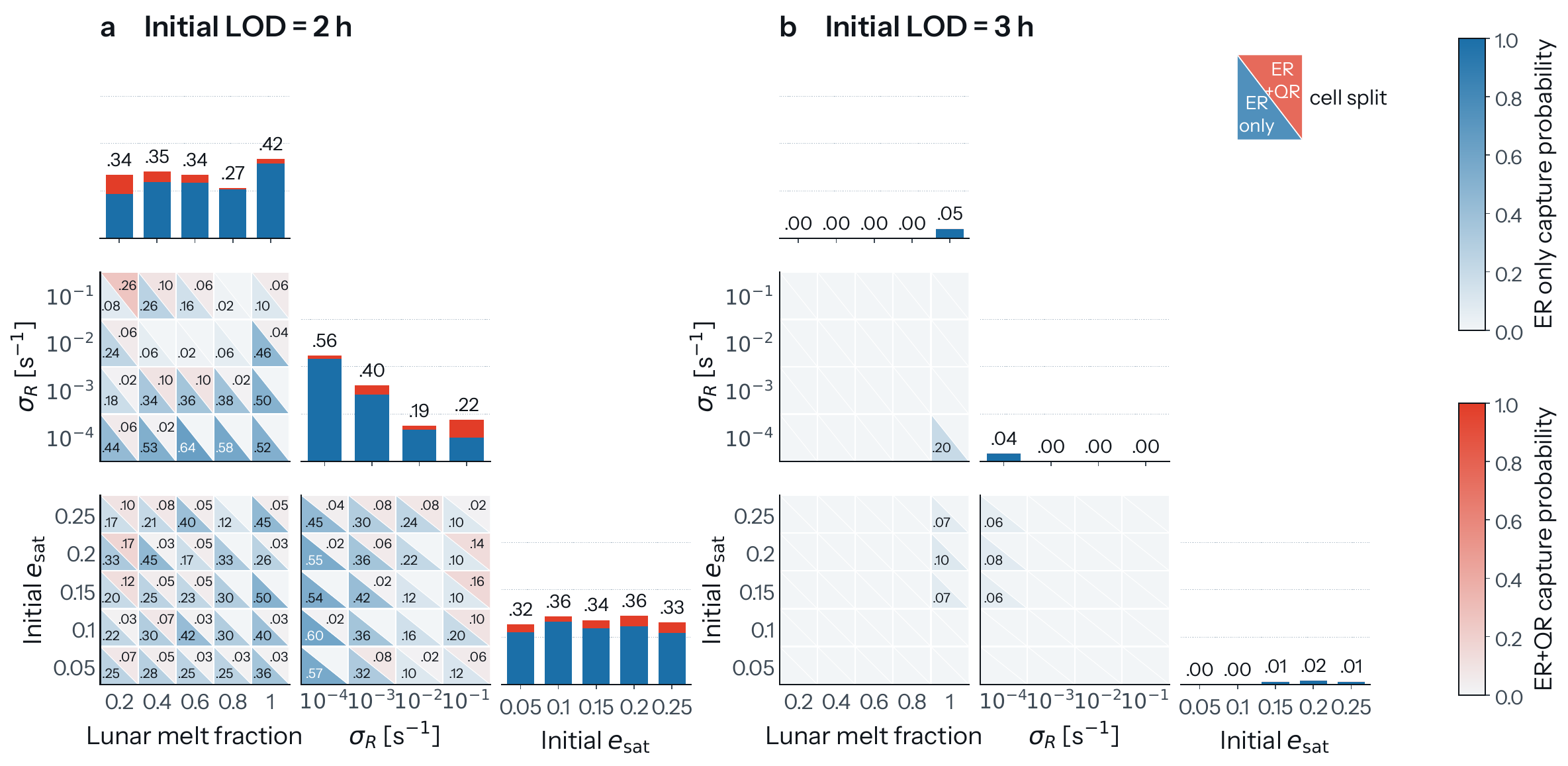}
    \caption{Probability of capture into the evection resonance for initial lengths of day of (a) 2\,h and (b) 3\,h, as a function of lunar melt fraction $\phi_\mathrm{m}$, Rayleigh drag $\sigma_\mathrm{R}$ and initial lunar eccentricity $e_0$. Each scenario is integrated for ten initial evection angles. In the off-diagonal panels, each cell is split into the probability of capture followed by a direct escape (ER only, lower left, blue) and of capture followed by a quasi-resonant phase (ER+QR, upper right, red), averaged over the remaining parameter. The diagonal panels show the same probabilities averaged over the other two parameters.}
    \label{fig:evec_cap}
\end{figure*}

\subsection{Evection resonance}\label{sec:evec}

\begin{figure*}
    \centering
    \includegraphics[width=1\linewidth]{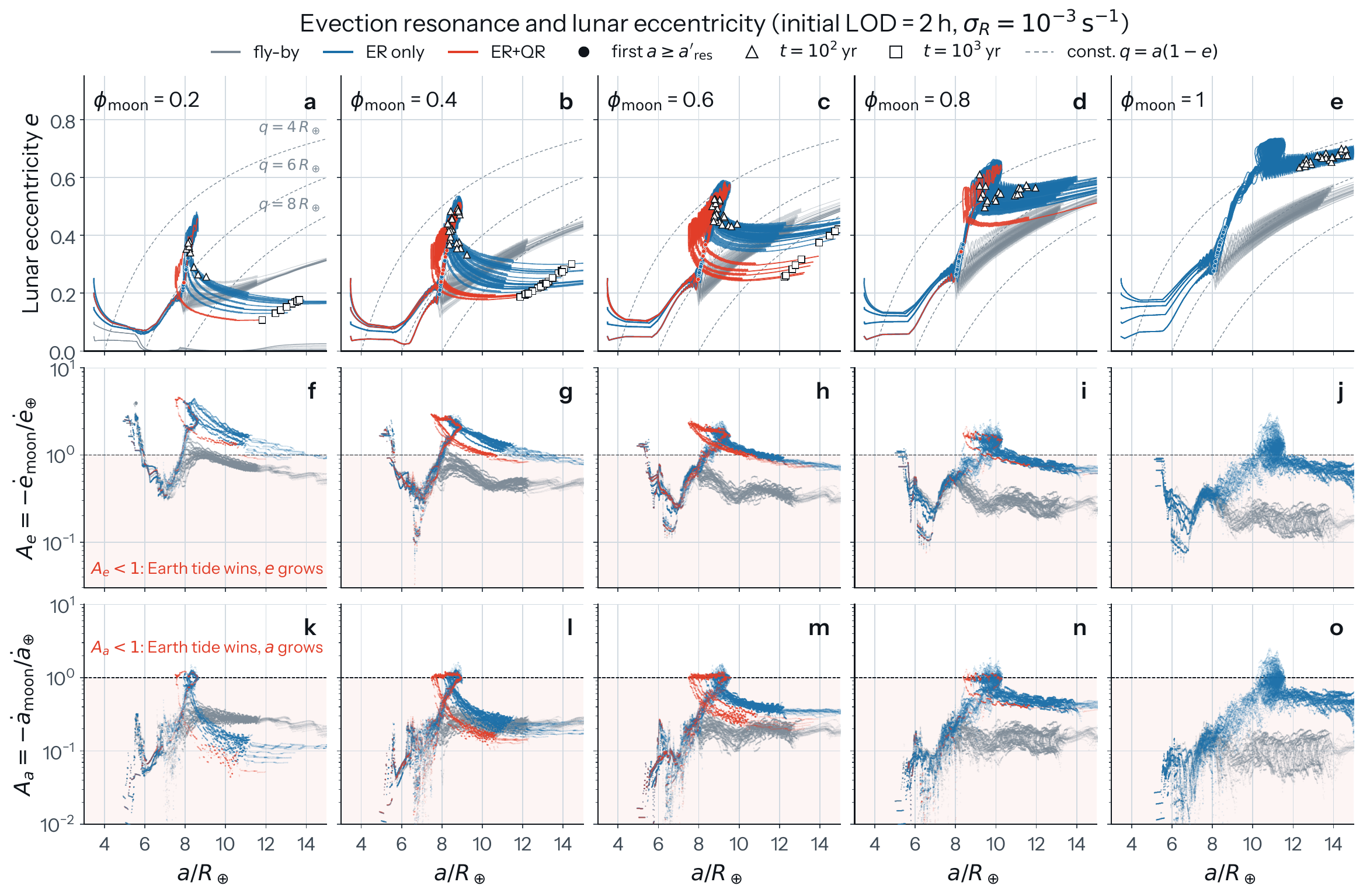}
    \caption{Lunar eccentricity and tidal balance through the evection resonance for an initial length of day of 2\,h and $\sigma_\mathrm{R} = 10^{-3}$\,s$^{-1}$, for lunar melt fractions $\phi_\mathrm{m} = 0.2$ to 1 (columns, 50 runs each). Top: eccentricity against semimajor axis for passage without capture (grey), ER only (blue) and ER+QR (red). Triangles and squares mark $t = 10^{2}$ and $10^{3}$\,yr, dashed lines constant pericentre distance. Middle and bottom: eccentricity and semimajor-axis components of the tidal parameter, $A_e = -\dot e_\mathrm{m}/\dot e_\oplus$ and $A_a = -\dot a_\mathrm{m}/\dot a_\oplus$. In the shaded region ($A < 1$) the terrestrial tide dominates.}
    \label{fig:evec_eccentricity}
\end{figure*}

Next we include the solar perturbation, and with it the evection resonance, which we follow through the evection angle $\phi_\mathrm{ev}$. The Moon encounters evection as its apsidal precession rate $\dot\varpi$ approaches the solar mean motion $n_\odot$ \citep{Touma_1998}. We focus on the early evolution, where the evection resonance acts on short timescales and a fixed lunar interior state is plausible. To test the sensitivity of our findings to the assumed lunar interior, we consider a broad range of lunar interiors, characterized by the global melt fraction $\phi_\mathrm{m}$ (Fig.~\ref{fig:moon_spectra}). Generally, the lunar response in the fluid regime weakens as $\phi_\mathrm{m}$ decreases and the Moon solidifies. On the approach to evection, terrestrial tides can excite eccentricity and lunar tides can damp it \citep{1966Icar....5..375G}. The balance between the two helps set the eccentricity at the encounter. To characterize the relative contributions of the terrestrial and lunar tides, prior studies defined the tidal$-A$ parameter \citep{Touma_1998, 1980M&P....23..185M}. These studies, however, did not account for the frequency-dependent response of the tidally forced bodies. Here we track the two tides using the signed ratios $A_a \equiv -\dot a_\mathrm{m}/\dot a_\oplus$ and $A_e \equiv -\dot e_\mathrm{m}/\dot e_\oplus$. Each rate is a contribution to the lunar orbit from the tide raised on the body indicated by its subscript. A ratio of unity marks cancellation of the two tidal contributions to that rate.

Capture into the evection resonance (ER) depends on the phase of the evection angle when the Moon reaches the resonance. For sampled initial day lengths and each combination of $\sigma_\mathrm{R}$, $\phi_\mathrm{m}$ and initial lunar eccentricity $e_0$, we  integrate ten trajectories with initial evection angles uniformly spaced over $[0^\circ, 180^\circ)$, since the resonant term is $\pi$-periodic (see Section~\ref{sec:orbit}). We identify capture by libration of $\phi_\mathrm{ev}$. We apply the numerical test within 35\% of the nominal resonance location $a_\mathrm{res}$, obtained by setting $\dot\varpi_{J_2}=n_\odot$ at the instantaneous terrestrial spin and lunar eccentricity. Within this window, the angle must reverse direction at least three times while remaining within an angular interval narrower than $\pi$ over at least ten consecutive time steps. When libration ends, a captured run either escapes directly to the exterior of $a_\mathrm{res}$ (ER only), or first enters a quasi-resonant phase (QR) interior to $a_\mathrm{res}$. In the latter case (ER+QR), $\phi_\mathrm{ev}$ circulates while the orbit contracts and the eccentricity decreases, before leaving the vicinity of evection. Runs that cross $a_\mathrm{res}$ with $\phi_\mathrm{ev}$ circulating throughout the encounter undergo passage without capture. The capture probability of a scenario is the fraction of the ten initial angles that are captured.

Panels (a) and (b) of Figure~\ref{fig:evec_cap} show the capture probabilities for initial terrestrial day lengths of 2 and 3\,h, respectively. These initial day lengths correspond to initial Earth--Moon angular momenta of $1.67\,L_\mathrm{EM}$ and $1.18\,L_\mathrm{EM}$, where $L_\mathrm{EM} = 3.44 \times 10^{34}$\,kg\,m$^{2}$\,s$^{-1}$ is the present budget. Across the sampled grid, 34\% of the 2\,h runs and 1\% of the 3\,h runs are captured. In the 2\,h runs, the capture fraction varies nonmonotonically with Rayleigh drag (as expected, given the fluid peak of dissipation). It is highest for the weakest drag, $\sigma_\mathrm{R} = 10^{-4}$\,s$^{-1}$, where 56\% of the runs enter the evection resonance, drops to 40\% and 19\% at $\sigma_\mathrm{R} = 10^{-3}$ and $10^{-2}$\,s$^{-1}$, and rises slightly to 22\% at $\sigma_\mathrm{R} = 10^{-1}$\,s$^{-1}$. For an initial length of day of 3\,h, capture occurs only for $\sigma_\mathrm{R} = 10^{-4}$\,s$^{-1}$ with a fully molten Moon.

For a 2\,h initial day, a mostly solid Moon is more likely to enter quasi-resonance once libration ends. This branch accounts for 30\% of captures at $\phi_\mathrm{m}=0.2$ and 2--6\% at $\phi_\mathrm{m}\geq0.8$. Overall, 13\% of captures in the 2\,h runs enter quasi-resonance. Among captured runs, quasi-resonance is also most frequent at the strongest Rayleigh drag. The effect of melt fraction on capture itself depends on drag. Averaged over drag, capture is most frequent for a fully molten Moon. At the weakest drag, it peaks at an intermediate melt fraction (Fig.~\ref{fig:evec_cap}a).

The tides largely erase the Moon's initial eccentricity and set its eccentricity at the evection encounter. In the runs shown in Fig.~\ref{fig:evec_eccentricity}, the lunar tide first damps $e$ for all lunar melt fractions. As the Moon recedes, $A_e$ falls below unity and the terrestrial tide excites eccentricity on the rest of the approach. The Moon reaches evection at $e\approx0.13$ for a mostly solid interior and $e\approx0.25$ for the most molten interiors. The loss of memory of $e_0$ helps explain why the capture fraction for a 2\,h initial day stays between 32 and 36\% across the sampled initial eccentricities (Fig.~\ref{fig:evec_cap}a). During libration, the lunar tide strengthens as eccentricity grows, and $A_e$ and $A_a$ both approach unity. In the ER+QR runs, the orbit continues to contract after libration ends, and the system leaves the vicinity of evection at smaller $a$ and lower $e$ than in the ER-only runs.

\begin{figure}[htb]
    \centering
    \includegraphics[width=\linewidth]{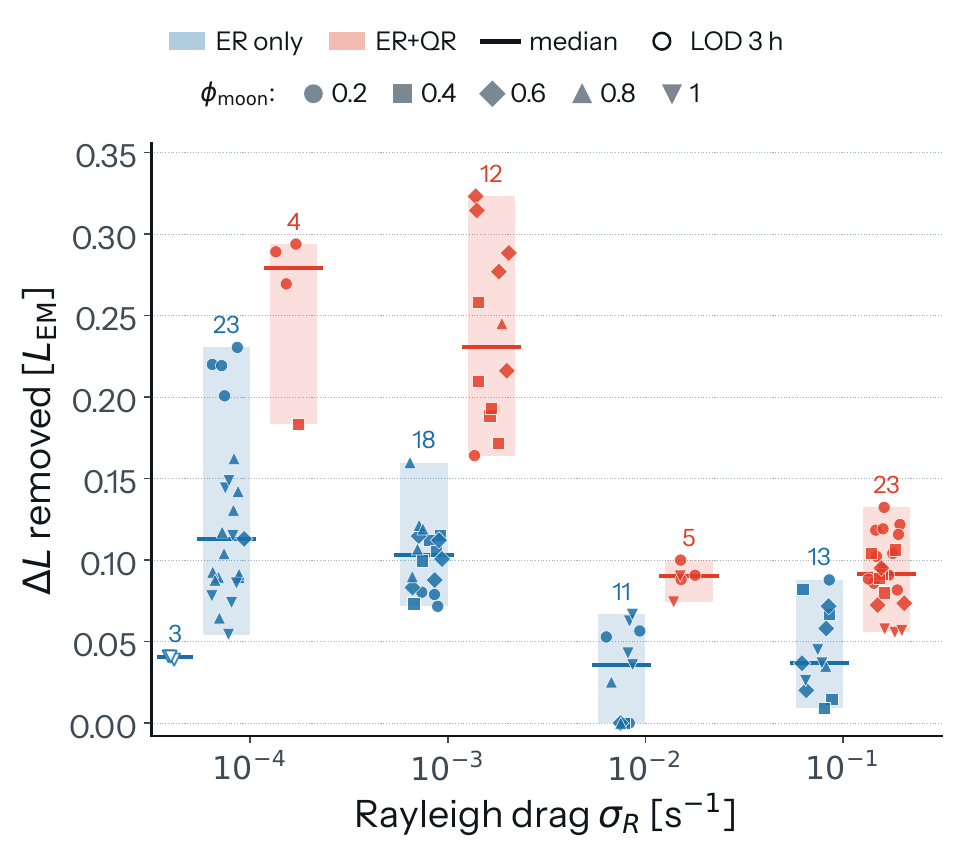}
    \caption{Angular momentum removed from the Earth--Moon system by the evection resonance against Rayleigh drag, for ER-only (blue) and ER+QR (red) runs with initial lengths of day of 2\,h (filled symbols) and 3\,h (open symbols). Symbols are individual runs, with marker shape giving the lunar melt fraction. Horizontal bars mark the median and shaded boxes the full range of each group, with the number of runs above.}
    \label{fig:evec_am}
\end{figure}

Figure~\ref{fig:evec_am} shows the angular momentum $\Delta L$  transferred from the Earth--Moon system to the Earth's heliocentric orbit for the 112 captured runs followed through escape. For a 2\,h initial terrestrial day, the largest $\Delta L$ among the runs followed through escape is $0.23\,L_\mathrm{EM}$ for the ER-only branch and  $0.32\,L_\mathrm{EM}$ for the ER+QR branch, compared with an initial excess of $0.67\,L_\mathrm{EM}$. At the same Rayleigh drag, the ER+QR runs typically remove two to three times as much angular momentum as the ER-only runs. For the 3\,h initial day, the loss is at most $0.05\,L_\mathrm{EM}$ against an initial excess of $0.18\,L_\mathrm{EM}$. Under the tidal histories modeled here, evection cannot reconcile a high-angular-momentum impact with the present Earth--Moon angular momentum budget.

\section{Discussion}\label{sec:discussion}

\subsection{Mantle solidification}

Without tides, an Earth-like planet becomes rheologically solid, apart from a thin unresolved near-surface layer, within 14 to $\sim 140$\,Myr after the Moon-forming impact, depending on $f$O$_2$ (Section~\ref{sec:atm_tides}). These timescales broadly agree with previous work \citep[see the inter-model comparison of][]{nicholls2026coupledatmosphereinteriormodel}, as does their strong dependence on oxygen fugacity \citep{Nicholls_2024_JGRP, vanDijk_2026}. The solidification rates diverge once H$_2$O contributes significantly to the atmosphere (VMR$\,\gtrsim 1\%$; Fig.~\ref{fig:melt_atm_vmr}).

Tides delay solidification by only 3 to 8\%, nearly independent of $\sigma_\mathrm{R}$, which mainly controls the early evolution. This follows from the main finding of this study: the orbital energy is dissipated in short bursts of high tidal efficiency, set by the terrestrial interior. Tidal heating exceeds the net atmospheric flux only during the first $\sim 10^{2}$\,yr and reaches at most about a third of it in the mush window (Figs.~\ref{fig:relaxation_window} and \ref{fig:radial_channels}), so the interior crystallizes on nearly the same timescale as without tides. The self-consistently dissipated energy, 3.2--4.4$\times10^{30}$\,J, confirms the fixed budget of $4\times10^{30}$\,J imposed by \citet{vanDijk_2026}, but not their long tidally supported epochs of radiative equilibrium (2--320\,Myr). After the mush window the mantle-averaged tidal power density falls to $10^{-13}$--$10^{-11}$\,W\,kg$^{-1}$, well below the $\gtrsim 10^{-10}$\,W\,kg$^{-1}$ ($\gtrsim 0.8$\,W\,m$^{-2}$) needed there to sustain a partially molten mantle. The residual melt is therefore held by the atmosphere, not by tides. This matches their strongest-heating case ($H_\mathrm{tide} = 10^{-7}$\,W\,kg$^{-1}$), in which a fixed budget is spent quickly and the mantle solidifies closest to the case without tides. The redox ordering of the solidification times is the same as in \citet{vanDijk_2026}, and all runs fall within the tidal dissipation timescale of $\sim 100$\,Myr proposed by \citet{Zahnle2007} and \citet{tidestimes}.

\subsection{Atmospheric composition}

A stronger effect on the magma ocean crystallization timescale follows from the atmospheric composition. We find that highly oxidized mantles outgas atmospheres rich in CO$_2$ and H$_2$O, while for less oxidizing cases the balance shifts towards CO and H$_2$. SO$_2$ is abundant only at IW+4 (6 to 11\%; $\lesssim 0.1$\% at IW+2), H$_2$S reaches 0.3\% at IW+0 and IW+2, N$_2$ makes up about 0.5\% in all cases, and NH$_3$ does not form in our redox range. The outgassed atmosphere is in chemical equilibrium with the melt at a fixed offset from the IW buffer, so the O$_2$ partial pressure is set by the buffer at the surface temperature. At IW+4 it is near $2\times10^{4}$\,bar while the mantle is fully molten, so the surface pressure starts at $\sim 2.4\times10^{4}$\,bar (beyond the axis of Fig.~\ref{fig:melt_atm_vmr}d) and falls to $\sim 2200$\,bar as the surface cools. At IW+0 and IW+2 this early O$_2$ is negligible.

The temporal evolution of the atmospheric composition gives further insight into the interior evolution at different redox states (Figure~\ref{fig:melt_atm_vmr}). The poorly soluble O$_2$, CO and CO$_2$ \citep{Lichtenberg2021} dominate early. While the mantle is partially molten ($0.19 \lesssim \phi \lesssim 0.6$) the surface pressure stays between 1500 and 3500\,bar, increasing with $f$O$_2$, H$_2$O makes up only 0.6 to 6\% (14 to 125\,bar), and H$_2$ matters only at IW+0 (0.9 to 7.2\%). The soluble H$_2$O is released mainly after this phase, raising the surface pressure to $1.8$, $2.7$ and $3.3\times10^{3}$\,bar at IW+0, +2 and +4 when the melt fraction levels off. Water therefore shapes how the planet leaves the partially molten phase and its final state more than the heat flux within it.

\begin{figure}[tb]
    \centering
    \includegraphics[width=1\linewidth]{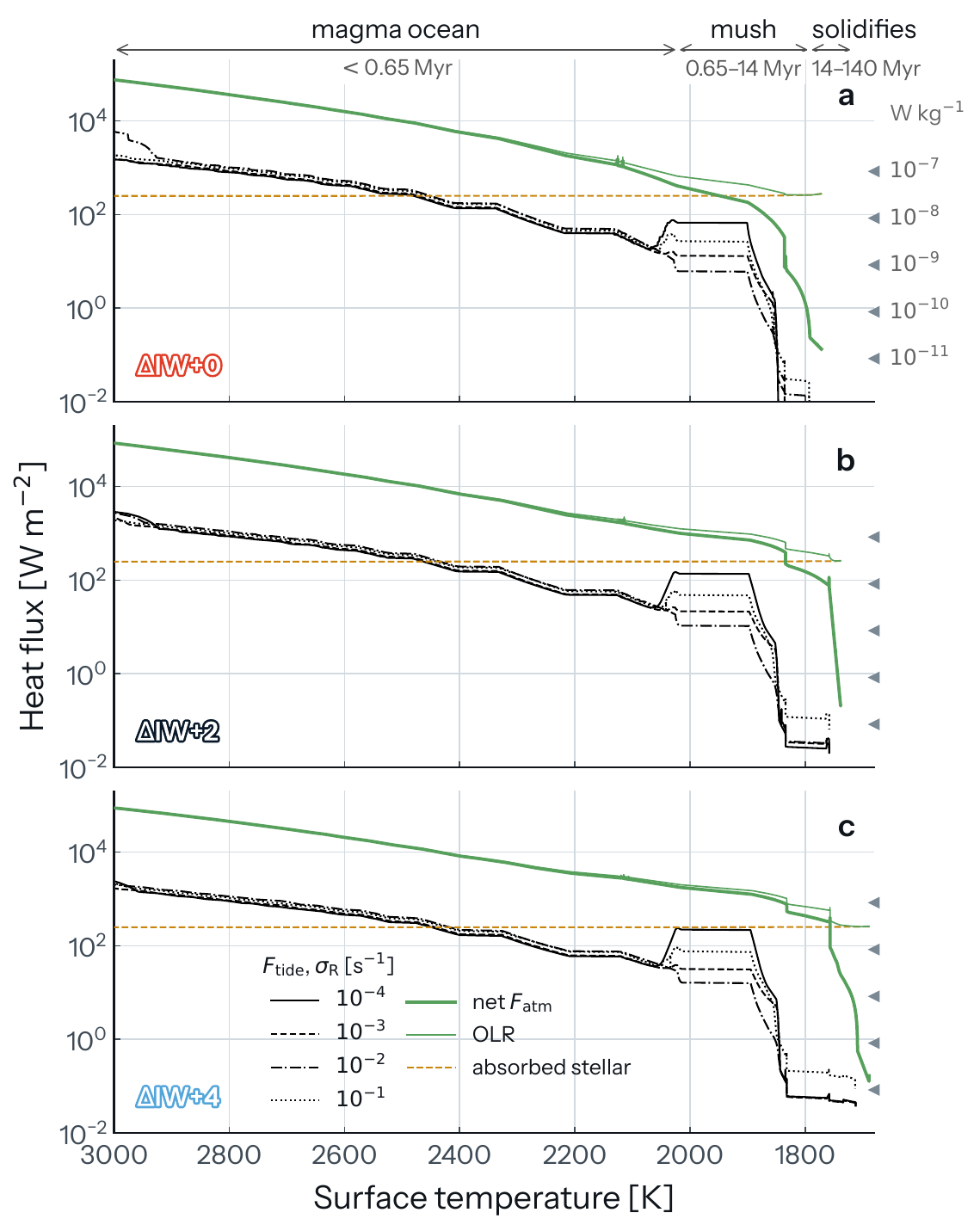}
    \caption{Heat fluxes against surface temperature for each oxidation state. Green: net atmospheric heat flux $F_\mathrm{atm}$ (thick) and outgoing longwave radiation (thin) of the run without tides; yellow dashed: absorbed stellar flux; black tidal heat flux of the runs with tides, with line style indicating $\sigma_\mathrm{R}$. Triangles on the right axis mark mantle-averaged tidal power densities in W\,kg$^{-1}$.}
    \label{fig:atm_tides_flux}
\end{figure}

Figure~\ref{fig:atm_tides_flux} compares the tidal heat flux with the heat that the planet loses to space through the three evolution epochs, against the surface temperature. Our tidal fluxes lie within the 0.1 to 100\,W\,m$^{-2}$ reported for tidally heated magma oceans \citep{Zahnle2007, Canup2023, Heller2021}. In the mush window the median is 5 to 41\,W\,m$^{-2}$ for $\log \sigma_\mathrm{R} = -3$ to $-1$ and 21 to 50\,W\,m$^{-2}$ for $\log \sigma_\mathrm{R} = -4$. The relaxation peak of the mantle raises this to peak values of 27 to 76 (IW+0), 36 to 149 (IW+2) and 47 to 240\,W\,m$^{-2}$ (IW+4) at $\phi \approx 0.44$, corresponding to a mantle-averaged power density of up to $3\times 10^{-8}$\,W\,kg$^{-1}$, comparable to the power densities found capable of maintaining global magma oceans \citep[e.g.][]{2021AsBio..21.1325B, nicholls_tides_2025, vanDijk_2026}. The tidal heating in the peak is, however, short-lived and lasts only through the mush window. Afterwards the tidal flux stays two to five orders of magnitude below the OLR and cooling is set by the atmosphere. At a given melt fraction the surface temperature hardly depends on the redox state, whereas the OLR differs by a factor of three to four (Section~\ref{sec:atm_tides}). After the fluid response ends, the OLR keeps falling at nearly constant surface temperature, from 551 to 257\,W\,m$^{-2}$ for a 31\,K change at IW+2 and from 878 to 262\,W\,m$^{-2}$ for 116\,K at IW+4, as H$_2$O and surface pressure rise and the atmosphere grows more opaque. The OLR then settles onto the absorbed stellar flux of $\approx 250$\,W\,m$^{-2}$, so the planet approaches radiative balance and the net flux available to cool the interior tends to zero.

Overall, we find that the redox state of the mantle sets the heat flux to space during the partially molten phase, through the composition of the atmosphere, while the tides barely affect the cooling. The time that the Moon can spend near the relaxation peak of the mantle and in its tail is therefore a property of the outgassed atmosphere. By extension, the volatile budget itself should shape the early lunar orbit. Shifts from formation, impacts, or escape would alter atmospheric opacity, mush-stage duration, and lunar migration, though we leave this sensitivity untested here, and refer to \citet{Nicholls_2024_JGRP}.

\subsection{Lunar interior \& orbit}\label{sec:lunar_sol}

We hold the lunar interior fixed during each simulation and represent its possible states by the global melt fraction $\phi_\mathrm{m}$.  Models of the lunar magma ocean give a wide range of thermal evolution timescales. \citet{ELKINSTANTON2011326} find that the magma ocean may rapidly solidify up to the formation of the plagioclase flotation crust within $\sim 10^{3}$\,yr, after which the insulating crust extends complete solidification to tens of Myr. In the thermochemical model of \citet{doi:10.1126/sciadv.aba8949} complete lunar solidification takes $\sim 200$\,Myr, and \citet{Zhao2025} argue that tidal heating of a partially molten magma ocean keeps it in a high-energy state for more than 150\,Myr. The first stage of solidification is comparable to the duration of the evection encounter, so the Moon may change from mostly molten to mostly solid during the resonance, while the later stages are slow enough for $\phi_\mathrm{m}$ to be effectively constant. Each $\phi_\mathrm{m}$ is therefore a snapshot, and our range of $\phi_\mathrm{m}$ a sensitivity study.

Our simulations separate the early orbital evolution into two regimes. During the first $\sim 10^{5}$\,yr the mantle responds as a fluid layer, and the Moon reaches $10\,R_\oplus$ within 1.6 to 18\,kyr for $\log\sigma_\mathrm{R} = -4$ to $-1$. The evection resonance, at $\sim 5$ to $8\,R_\oplus$ for the angular momenta considered here \citep[e.g.][]{Touma_1998, rufu2019, Rufu_2026}, is therefore met in this phase. The early path set by the Rayleigh drag controls whether the Moon enters the evection resonance. The later evolution, through the Maxwell peak to the end of the fluid response, sets the distance at which the Moon leaves the magma ocean epoch. At the end of the fluid phase our distances agree with \citet{farhat2025tides}, who use the same Rayleigh-drag description over the same range of $\sigma_\mathrm{R}$ and find that the Moon reaches at least $14\,R_\oplus$, most likely 20 to $25\,R_\oplus$, and up to $\sim 30\,R_\oplus$ for a long-lived magma ocean. After 1\,Myr our runs are at 20 to $21\,R_\oplus$ for $\log\sigma_\mathrm{R} = -1$, 26 to $28\,R_\oplus$ for $-2$, $26\,R_\oplus$ for $-3$ and 19 to $25\,R_\oplus$ for $-4$.

The two models differ in how the final distance depends on drag. In both, intermediate drag ($\sigma_\mathrm{R} \approx 10^{-3}$\,s$^{-1}$) migrates fastest in the fluid phase, where the fluid tidal peak meets the early forcing frequencies. In our runs, however, the weakest drag migrates furthest by the end of the mush phase at IW+0 and IW+2 (40 and 29\,$R_\oplus$), while at IW+4 the three weaker drags end within $0.2\,R_\oplus$ of each other ($26\,R_\oplus$). These discrepancies arise in the mush phase. Here weak drag leaves the shear dissipation of the Maxwell relaxation peak intact, whereas stronger drag suppresses it (Section~\ref{sec:channels}). The time spent near the peak grows with the lifetime of the partially molten mantle, set by the atmosphere. \citet{farhat2025tides} instead assume a thin, dry atmosphere, a magma ocean lifetime of $\sim 100$\,kyr, and no mush dissipation.

The late migration for the case with $\sigma_\mathrm{R} \approx 10^{-4}$\,s$^{-1}$ at IW+0 resembles resonance locking \citep{1999A&A...350..129W, Witte2001}, a mechanism invoked for the rapid migration of the moons of Jupiter and Saturn \citep{10.1093/mnras/stw609}. However, since the tidal flux stays below a third of the net atmospheric flux, it is too small to hold the mantle on the relaxation peak. The extended migration of the IW+0 run thus follows from slow cooling alone and migration is limited by solidification, as in the ``tethered Moon'' of \citet{ZAHNLE201574}.

Our results lie between the limited recession to 7 to $9\,R_\oplus$ found by \citet{KORENAGA2023115564} for a solid tidal response, and the recession beyond $40\,R_\oplus$ of \citet{ZAHNLE201574}, driven by the delayed solidification under a blanketing atmosphere. Cases with IW+0 cool the slowest and approach the latter (29 to $43\,R_\oplus$ when the melt fraction levels off). On longer timescales, our final distances of 22 to $29\,R_\oplus$ for IW+2 and IW+4 terminate around the distance at which the ocean-tide history of \citet{farhat2022resonant} levels off, $\sim 100$ to 150\,Myr after the impact. Our tracks thus connect to the backward-evolved ocean-tide evolution, which makes them indirectly compatible with the geological record.

The Laplace plane transition (LPT) lies at 16 to $22\,R_\oplus$ for 100 to 180\% of the present angular momentum \citep{cuk2016tidal}. All runs cross it during the magma ocean phase, passing $21\,R_\oplus$ after 0.20 to 0.21\,Myr for $\log\sigma_\mathrm{R} = -3$ and $-2$ and after 0.7 to 1.4\,Myr for $-4$ and $-1$. \citet{Nimmo2024} attribute the cluster of lunar ages at $\sim 4.35$\,Ga, including a spike in zircon ages \citep{doi:10.1126/sciadv.adn9871}, to tidal heating of the Moon during the LPT, and infer that the Moon formed at least $\sim 80$\,Myr before this event. In their model the delay follows from a constant, weakly dissipative Earth, with a time-averaged $Q_\oplus$ larger than that of the present solid Earth. Our results do not support a slow approach to the LPT during the magma ocean epoch: with a molten or partially molten Earth, the Moon reaches the LPT within $\sim 1$\,Myr. If the age cluster records the LPT, the delay must instead come from a long residence near the LPT \citep[e.g.][]{TianNimmo2026}, or from a different heating event. Our coplanar model does not follow the lunar inclination, and therefore cannot determine the LPT dynamics or the heating during it.

For a high-angular-momentum system, the evection resonance is encountered $\sim 10$\,yr ($\log\sigma_\mathrm{R} = -4$) to $\sim 2$\,kyr ($-1$) after the start. Capture generally requires a slow crossing compared with the libration period of the evection angle and a moderate ratio $A$ of lunar to terrestrial dissipation \citep{Touma_1998, rufu2019, Ward2020}. We find that capture is also possible for a rapidly migrating Moon, most often at the weakest drag (Section~\ref{sec:evec}). Here the strong terrestrial tide that drives the fast migration also pumps the eccentricity before the encounter ($A_e < 1$ between 6 and $8\,R_\oplus$), so the Moon arrives with $e \approx 0.46$ for $\log\sigma_\mathrm{R} = -4$ and $e \approx 0.22$ for $-3$, instead of on the low-eccentricity orbit of earlier studies \citep{Touma_1998}. A larger eccentricity widens the resonance and shortens its libration period, extending the range of migration rates that allow capture \citep{2006MNRAS.365.1367Q, 2011MNRAS.413..554M}. During the crossing the migration also slows by a factor of 2 to 3 within 5 to 10\,yr, mostly because the tidal migration rate scales as $a^{-11/2}$. For $\log\sigma_\mathrm{R} = -2$ and $-1$ the Moon arrives slowly but with $e \approx 0$, because the lunar tide damps the eccentricity, and only runs that retain $e \approx 0.1$ are captured.

The angular momentum removed, a median of 0.04 to 0.11\,$L_\mathrm{EM}$ per drag value for the formal resonance and at most 0.32\,$L_\mathrm{EM}$ with a quasi-resonant phase, is far below the excess of a high-angular-momentum system. This agrees with \citet{Rufu_2026}, who find that the Moon always leaves the resonance with $L \gtrsim 1.4\,L_\mathrm{EM}$. Substantial removal in earlier constant-$Q$ studies requires a long quasi-resonance or limit cycle and a terrestrial $Q/k_2 \gtrsim 10^{3}$ \citep{WISDOM2015138, TIAN201790, rufu2019}, one to three orders of magnitude above the $Q/k_2 \sim 4$ to 40 of our fluid magma ocean. Our results thus add to the evidence that evection alone cannot remove the excess angular momentum of a high-angular-momentum Earth--Moon system. 

The two bodies control different aspects of the encounter. The terrestrial drag sets how much angular momentum is removed, with the most (0.16 to $0.32\,L_\mathrm{EM}$) for $\sigma_\mathrm{R} \leq 10^{-3}$\,s$^{-1}$ runs that enter quasi-resonance for $\sim 100$ to 200\,yr. The lunar melt fraction sets the branch, with quasi-resonance most common for a mostly solid Moon. In both bodies the tidal response is concentrated in narrow peaks, and the outcome depends on how the forcing frequencies move relative to them. Capturing the exact intrinsic response therefore requires a resolved description of the resonant response of both magma oceans, and tighter constraints on the Rayleigh drag. As the lunar tidal response grows with the eccentricity, additional dissipation in the lunar magma ocean and changes to the lunar intrinsic tidal response can further affect the early orbit \citep{CHEN2016132}, a solidifying Moon could therefore also feed back on the encounter. Coupled thermal--orbital models show this feedback to first order: tidal heating of the lunar lid lowers its $Q$, increases $A$, damps the eccentricity, and causes an early exit from the formal resonance \citep{MEYER20101, TIAN201790}, and stronger lunar dissipation reduces the angular momentum removed \citep{Rufu_2026}. Similar to the Earth, a partially molten Moon would also experience enhanced dissipation around the Maxwell relaxation peak. Following Section~\ref{sec:mush_phase}, a more detailed interior response alone changes where dissipation is concentrated, but the timescale of dissipation is set by the cooling rate, and therefore by the atmosphere. A partial model that improves the interior without the atmosphere, or vice versa, may thus change the capture probability without constraining how long the system remains in resonance. Quantifying the role of evection requires the coupled interior--atmosphere--tidal evolution of both bodies, as done here for the Earth alone.

\subsection{From magma ocean tides to the first habitable surface}\label{sec:disc_habitability}

\begin{figure}[htbp]
    \centering
    \includegraphics[width=\linewidth]{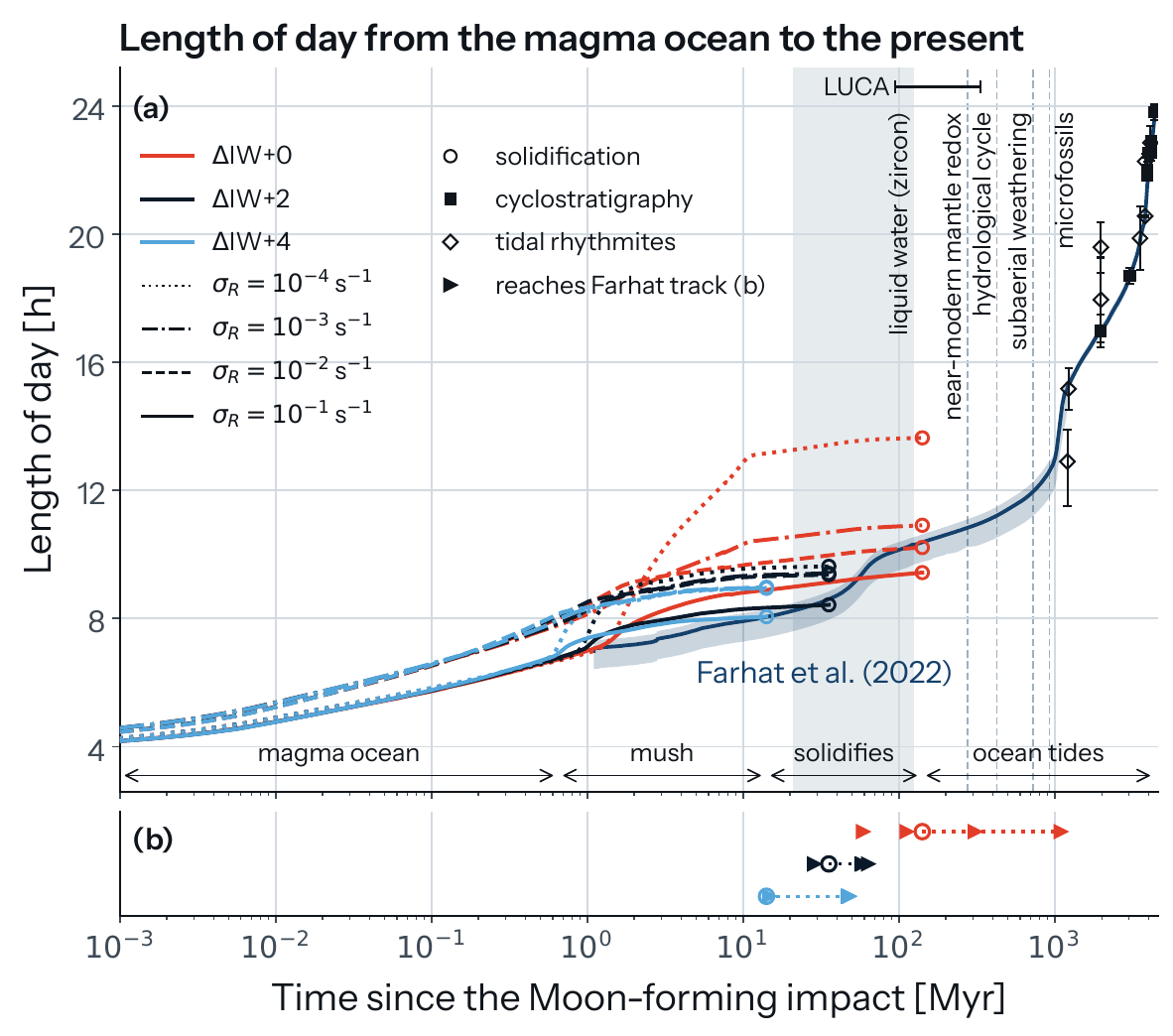}
    \caption{Length of day from the Moon-forming impact to the present. (a) Coupled runs (colour: oxygen fugacity; line style: Rayleigh drag $\sigma_\mathrm{R}$), shown until the quasi-steady solidification state (circles). Blue: ocean-tide solution of \citet{farhat2022resonant} (combined model). Symbols: length of day from cyclostratigraphy and tidal rhythmites compiled by \citet{farhat2022resonant}, and the Moodies tidal deposits at 3.22\,Ga \citep{Eulenfeld2023}. Dated records, placed for an impact at 4.425\,Ga \citep{doi:10.1126/sciadv.aba8949}: liquid water from zircons \citep{Wilde2001-yw, Mojzsis2001-vv, BellFournier2026}, LUCA \citep{Moody2024}, near-modern mantle redox \citep{Houchin2026}, hydrological cycle \citep{Gamaleldien2024}, subaerial weathering \citep{Roerdink2022} and microfossils \citep{BellFournier2026}. (b) Ocean-onset window per oxygen fugacity: from solidification (circle) to the time at which the \citet{farhat2022resonant} track reaches each run's length of day at solidification (triangles, one per $\sigma_\mathrm{R}$).}
    \label{fig:handover}
\end{figure}

Figure~\ref{fig:handover} places the coupled runs in the full history of the Earth's rotation. Magma ocean tides initiate the despinning of the Earth, the runs level off at 8.1--9.6\,h for $\Delta$IW$+2$ and $+4$ and at 9.4--13.6\,h for $\Delta$IW$+0$ within 0.6--8\,Myr of the impact. During the plateau phase the length of day increases only slowly, through the residual tides.

Given the weak tidal dissipation in the final plateau phase, we find that tidal heating cannot resolve the faint young Sun paradox, as the global tidal flux falls below 1\,W\,m$^{-2}$ within 1.2--10.5\,Myr. This agrees with \citet{Heller2021}, who find that $\sim$10\,W\,m$^{-2}$ over 100\,Myr warms the surface by at most 5\,$^\circ$C, and with \citet{Biewald2024}, who find a global warming below 0.05\,$^\circ$C from tidal heating of a water ocean. In the quasi-steady state the surface is still at 1720--1800\,K under a 1800--3300\,bar atmosphere, the tidal flux has dropped to $10^{-3}$--$10^{-1}$\,W\,m$^{-2}$, and the Moon is effectively parked. Since we do not model condensation, the step to a water ocean lies beyond solidification and outside of the simulated regime. 

For a Moon that continues on the \citet{farhat2022resonant} track, an ocean must form by the time that track reaches the run's plateau. We define the ocean-onset window as the time between solidification and this encounter (Fig.~\ref{fig:handover}b). These windows fall within the zircon evidence for liquid water at 4.40--4.30\,Ga \citep{Wilde2001-yw, Mojzsis2001-vv, BellFournier2026}, about 20--125\,Myr after an impact at 4.425\,Ga \citep{doi:10.1126/sciadv.aba8949}. For two of the four $\Delta$IW$+0$ runs the track passes the plateau 59 and 112\,Myr after the impact, before these runs solidify around 141\,Myr. In these runs the Moon would lag the ocean-tide history and require weaker early ocean dissipation than the best fit of \citet{farhat2022resonant}. Since the day only lengthens after solidification, the 12.9\,h (11.5--13.9\,h) inferred for the 3.22\,Ga Moodies tidal deposits \citep[][see also \citealt{deAzarevich2017}]{Eulenfeld2023} is an upper limit on the length of day at solidification. All runs satisfy its upper bound, the $\Delta$IW$+0$, $\sigma_\mathrm{R}=10^{-4}$\,s$^{-1}$ run only marginally (13.6\,h). The records of a hydrological cycle by 4.0\,Ga \citep{Gamaleldien2024}, a near-modern mantle redox state by 4.15\,Ga \citep{Houchin2026} and LUCA at 4.09--4.33\,Ga \citep{Moody2024} all postdate the solidification of every run and do not discriminate between our scenarios. The Moon's distance at the plateau, 22--43\,$R_\oplus$, overlaps the 10--35\,$R_\oplus$ estimated by \citet{vanDijk_2026} from the tidal quality factor.

\subsection{Limitations}\label{sec:limitations}

We evolve the Earth with a self-consistent, coupled interior--atmosphere model, but prescribe the lunar interior and give the Moon no atmosphere. Each $\phi_\mathrm{m}$ is therefore a snapshot, and the thermal evolution of the Moon remains open (Section~\ref{sec:lunar_sol}). The orbit is coplanar, so obliquity tides, the lunar inclination and the dynamics of the Laplace plane transition are not followed, and our evection results apply to the coplanar case. The fluid response of the magma ocean is described by a non-rotating column with a uniform Rayleigh drag. Its value is not known, which is why we vary it over three orders of magnitude, and in the underdamped regime ($\sigma_\mathrm{R} < \sigma_n$) the Coriolis force, which splits the gravity-wave resonances into Hough modes, can no longer be neglected. The mush response depends on the adopted Andrade parameters, the critical melt fractions of the viscous and elastic transitions and the mixing law of the moduli. Our choices follow the literature cited in Section~\ref{sec:methodology}, but other choices can shift the strength and melt fraction of the relaxation peak. We include only the degree-2 tide. For the Earth, we consider a single volatile budget, that of the modern Earth, and hold its redox state fixed in time. In reality, the oxidation state of the mantle evolves during and after magma ocean crystallization \citep{2019E&PSL.52615770P, Schaefer2024}, which changes the composition of the outgassed atmosphere and hence the cooling rate. We do not include clouds, condensation, atmospheric escape, or later giant impacts that could deliver volatiles and re-melt the Earth or the Moon. Without condensation and escape, the late evolution ends in a radiative steady state with a small residual melt fraction, which we refer to as solidification.

\section{Conclusions}\label{sec:conclusion}

The coupled thermal and orbital evolution of Earth and the Moon from their molten post-impact states shaped Earth's early surface environment and provides a dynamical test of lunar formation scenarios. For this purpose, we developed and introduced \texttt{Obliqua}, a multiphase tidal framework that self-consistently computes deformation and dissipation in fluid, partially molten, and solid layers. We coupled it to \texttt{PROTEUS} and simulated Earth's cooling and outgassing together with the spins and mutual orbit of the two bodies. Our main findings are as follows.

\begin{itemize}
    \item In an isolated Earth--Moon system, multiphase terrestrial tides drive the Moon from near the Roche limit to $22$--$43\,R_\oplus$ within $1$--$10$\,Myr. Lunar recession is rapid in two stages, first when drag dominates tidal dissipation in the largely molten terrestrial mantle, and again when shear dissipation peaks as the mushy mantle crystallizes.
    \item Tidal dissipation is enhanced during the second episode as the mantle passes through its Maxwell relaxation peak as its global melt fraction  falls from about 0.55 to 0.38. Atmospheres outgassed by more reduced mantles slow cooling through this interval, prolonging strong dissipation and allowing the Moon to recede farther.    
    \item Tidal heating contributes negligibly to mantle cooling (a 3--8\% delay effect). It exceeds the net atmospheric heat flux only during the first $\sim 10^{2}$\,yr. In contrast, lowering the mantle's oxygen fugacity from IW+4 to IW+0 increases the solidification timescale by more than an order of magnitude.
    \item Within 0.6--8\,Myr of the impact, Earth's day reaches 8.1--13.6\,h across the runs and lengthens only slowly thereafter under residual tides as the mantle continues to cool toward its quasi-steady state. For some runs, matching the day length at that later state to the ocean-tide track of \citet{farhat2022resonant} gives a handover window that overlaps the ages of Hadean zircons interpreted as evidence for liquid surface water.
    \item Under the tidal histories modeled here, evection alone cannot reconcile a high-angular-momentum impact with the present Earth--Moon system. Even with a subsequent quasi-resonant phase, the largest loss among the runs followed through escape is $0.32\,L_\mathrm{EM}$, compared with an initial excess of $0.67\,L_\mathrm{EM}$ for a 2\,h terrestrial day. This agrees with \citet{Rufu_2026}, who also find that the Moon escapes evection before the required angular momentum is removed. Reproducing the present angular momentum therefore requires either an additional mechanism for angular momentum loss or a Moon-forming impact that leaves the system with angular momentum closer to its present value.
\end{itemize}

Several extensions would improve the model. First, Earth's rotation through the full Coriolis force would capture the coupling between spherical-harmonic degrees and the inertial waves in deep fluid layers, and extend the model to weaker Rayleigh drag. Second, radially varying drag profiles derived from crystal content, melt viscosity and boundary-layer friction would replace the uniform free parameter. Third, alternative visco-elastic laws, such as the Sundberg--Cooper model, would test the sensitivity of dissipation in the mush. Fourth, modelling solid-state mantle convection would connect the magma ocean phase to later solid-body tides. Fifth, coupling water-ocean tides and atmospheric escape would provide a continuous transition from magma ocean to ocean-tide evolution. Finally, an evolving lunar interior and a non-coplanar orbit are needed to follow evection and the Laplace plane transition self-consistently.

\section{Data Availability}\label{sec:data_avail}
\noindent \texttt{PROTEUS}\footnote{\url{https://github.com/FormingWorlds/PROTEUS}}, \texttt{Obliqua}\footnote{\url{https://github.com/FormingWorlds/Obliqua}}, \texttt{Aragog}\footnote{\url{https://github.com/FormingWorlds/aragog}}, \texttt{AGNI}\footnote{\url{https://github.com/nichollsh/AGNI}}, and \texttt{CALLIOPE}\footnote{\url{https://github.com/FormingWorlds/CALLIOPE}} are open source software available on GitHub. \texttt{Obliqua} started as a fork of \texttt{Love.jl}\footnote{\url{https://github.com/hamishHay/Love.jl}}  \citep{Hay_2019, hay2025}.

\begin{acknowledgments}
\noindent The authors thank Mara Attia for insightful discussions that helped to improve the manuscript. This project was supported by the Branco Weiss Foundation, the Netherlands eScience Center (PROTEUS project, NLESC.\-OEC.\-2023.\-017), the Alfred P. Sloan Foundation (AEThER project, G202114194), NASA’s Nexus for Exoplanet System Science research coordination network (Alien Earths project, 80NSSC21K0593), and the NWO NWA-ORC PRELIFE Consortium (PRELIFE project, NWA.1630.23.013). H.N. acknowledges support from STFC grant UKRI1184. M.F. is supported by the Miller Institute for Basic Research in Science, University of California Berkeley. This work made use of the Claude Code command-line tool (Opus 5.5) for code assistance and language revision.
 \end{acknowledgments}

\begin{contribution}
Conceptualization: M.D., T.L., M.F., H.N., 
Methodology: M.D., M.F., H.N., T.L.,
Software: M.D., H.N., T.L., M.F.,
Validation: M.D., M.F., H.N., T.L.,
Formal analysis: M.D.,
Investigation: M.D.,
Resources: T.L.,
Data Curation: M.D.,
Writing - Original Draft: M.D.,
Writing - Review \& Editing: M.D., M.F., H.N., T.L.,
Visualization: M.D.,
Supervision: M.F., H.N., T.L.,
Project administration: T.L.,
Funding acquisition: T.L.
\end{contribution}

\bibliography{sample701}{}
\bibliographystyle{aasjournalv7}

\appendix
\renewcommand{\theHequation}{app.\theequation}

\section{Motion matrices and Core solution vector}

\subsection{Motion matrices}\label{sec:motion_matrix}

In single-phase solid and fluid layers, the motion matrix including inertia is \citep[e.g.][]{sabadini2016global}
\begin{equation}\label{eq:motion_matrix6}
    \pmb{A}_n^{(6)} =
    \begin{pmatrix}
    -\dfrac{2\lambda}{r\beta} & \dfrac{n(n+1)\lambda}{r\beta} & \dfrac{1}{\beta} & 0 & 0 & 0 \\[1em]
    -\dfrac{1}{r} & \dfrac{1}{r} & 0 & \dfrac{1}{\mu} & 0 & 0 \\[1em]
    \dfrac{4}{r}\left(\dfrac{3\kappa\mu}{r\beta} - \rho g\right) - \rho\sigma^2 &
    \dfrac{n(n+1)}{r}\left(\rho g - \dfrac{6\kappa\mu}{r\beta}\right) &
    -\dfrac{4\mu}{r\beta} & \dfrac{n(n+1)}{r} & \dfrac{(n+1)\rho}{r} & -\rho \\[1em]
    \dfrac{1}{r}\left(\rho g - \dfrac{6\kappa\mu}{r\beta}\right) &
    \dfrac{2\mu}{r^2}\left[n(n+1)\left(1 + \dfrac{\lambda}{\beta}\right) - 1\right] - \rho\sigma^2 &
    -\dfrac{\lambda}{r\beta} & -\dfrac{3}{r} & -\dfrac{\rho}{r} & 0 \\[1em]
    4\pi G\rho & 0 & 0 & 0 & -\dfrac{n+1}{r} & 1 \\[1em]
    \dfrac{4\pi G\rho\,(n+1)}{r} & -\dfrac{4\pi G\rho\,n(n+1)}{r} & 0 & 0 & 0 & \dfrac{n-1}{r}
    \end{pmatrix},
\end{equation}
with tidal degree $n$, forcing frequency $\sigma$, density $\rho$ and gravity $g$ at radius $r$, gravitational constant $G$, and
\begin{equation}
    \lambda = \kappa - \tfrac{2}{3}\mu, \qquad \beta = \lambda + 2\mu .
\end{equation}
Here $\mu$ and $\kappa$ stand for the complex moduli $\tilde\mu(\sigma)$ and $\tilde\kappa(\sigma)$ of Sect.~\ref{sec:tides}. In dragged layers the entry $(4,2)$ is modified as in Eq.~\ref{eq:A_drag}.

In mush layers ($v > 0$) the state vector is extended by the pore pressure $P$ and the radial melt flux $W$ (Eq.~\ref{eq:y_functions_mush}), and the motion matrix takes the block form
\begin{equation}\label{eq:motion_matrix8}
    \pmb{A}_n =
    \begin{pmatrix}
    \pmb{A}_n^{(6)}\big|_{\kappa \to \kappa_d} + \rho_\mathrm{liq}^2\Lambda\, \pmb{a}\,\pmb{b}^T & \pmb{A}_n^{(6,2)} \\[0.5em]
    \pmb{A}_n^{(2,6)} & \pmb{A}_n^{(2,2)}
    \end{pmatrix},
    \qquad
    \Lambda = \frac{i k\, n(n+1)}{\sigma\,\eta_\mathrm{liq}\, r^2},
\end{equation}
where the top-left block is Eq.~\ref{eq:motion_matrix6} with the drained modulus $\kappa_d$ in place of $\kappa$ (so $\lambda \to \lambda_d = \kappa_d - \tfrac{2}{3}\mu$ and $\beta \to \beta_d = \lambda_d + 2\mu$), $\pmb{a} = (0, 0, g, 0, 0, -4\pi G)^T$, $\pmb{b} = (g, 0, 0, 0, -1, 0)^T$, and
\begin{equation}
    \pmb{A}_n^{(6,2)} =
    \begin{pmatrix}
    \dfrac{\alpha}{\beta_d} & 0 \\[1em]
    0 & 0 \\[1em]
    \rho_\mathrm{liq} g\Lambda - \dfrac{4\alpha\mu}{r\beta_d} & \dfrac{\rho_\mathrm{liq}^2 g^2 \Lambda}{v} - \dfrac{4\rho_\mathrm{liq} g}{r} \\[1em]
    \dfrac{2\alpha\mu}{r\beta_d} & \dfrac{\rho_\mathrm{liq} g}{r} \\[1em]
    0 & 4\pi G\rho_\mathrm{liq} \\[1em]
    -4\pi G\rho_\mathrm{liq}\Lambda & 4\pi G\rho_\mathrm{liq}\left(\dfrac{n+1}{r} - \dfrac{\rho_\mathrm{liq} g\Lambda}{v}\right)
    \end{pmatrix},
\end{equation}
\begin{equation}
    \pmb{A}_n^{(2,6)} =
    \begin{pmatrix}
    \dfrac{4\rho_\mathrm{liq} g}{r} - \dfrac{\rho_\mathrm{liq}^2 g^2\Lambda}{v} &
    -\dfrac{n(n+1)\rho_\mathrm{liq} g}{r} & 0 & 0 &
    \dfrac{\rho_\mathrm{liq}^2 g\Lambda}{v} - \dfrac{(n+1)\rho_\mathrm{liq}}{r} & \rho_\mathrm{liq} \\[1em]
    \rho_\mathrm{liq} g\Lambda - \dfrac{4\alpha\mu}{r\beta_d} &
    \dfrac{2\alpha\mu\, n(n+1)}{r\beta_d} & -\dfrac{\alpha}{\beta_d} & 0 &
    -\rho_\mathrm{liq}\Lambda & 0
    \end{pmatrix},
\end{equation}
\begin{equation}
    \pmb{A}_n^{(2,2)} =
    \begin{pmatrix}
    -\dfrac{\rho_\mathrm{liq} g\Lambda}{v} &
    -\dfrac{i\sigma\eta_\mathrm{liq}}{k} + \dfrac{1}{v}\left[\dfrac{4\rho_\mathrm{liq} g}{r} - 4\pi G(\rho - v\rho_\mathrm{liq})\rho_\mathrm{liq} - \dfrac{\rho_\mathrm{liq}^2 g^2\Lambda}{v}\right] \\[1em]
    \Lambda - S - \dfrac{\alpha^2}{\beta_d} &
    \dfrac{\rho_\mathrm{liq} g\Lambda}{v} - \dfrac{2}{r}
    \end{pmatrix}.
\end{equation}
Here $\mu$ and $\kappa_d$ are complex moduli, $\rho_\mathrm{liq}$, $\kappa_\mathrm{liq}$ and $\eta_\mathrm{liq}$ are the density, bulk modulus and viscosity of the melt, $k$ is the permeability, and the Biot coefficient $\alpha$ and the storativity $S$ follow from Eq.~\ref{eq:kappa_u}. The matrix is that of \citet{hay2025} rewritten for the melt flux $W$ instead of the relative displacement $R$. The terms in $\Lambda$ come from the tangential Darcy flow of the melt, the term $-i\sigma\eta_\mathrm{liq}/k$ from the Darcy resistance to radial flow, and the terms in $G$ from self-gravitation.

Turbulent dissipation is represented by a Rayleigh drag $\sigma_\mathrm{R}$ on the horizontal motion, which turns the tangential inertia into $\rho\sigma(\sigma - i\sigma_\mathrm{R})$:
\begin{equation}\label{eq:A_drag}
    \pmb A_n \Rightarrow \pmb A_n + i\sigma \rho\sigma_\mathrm{R}\,\pmb e_4\pmb e_2^T ,
\end{equation}
with $\pmb e_4$ and $\pmb e_2$ the unit vectors of $Y$ and $V$. The radial inertia is left unchanged, so the drag of the thin-shell (Laplace tidal) equations is recovered for a thin layer.

\subsection{Core solution vector}\label{sec:core_vectors}

The integration starts at the core-mantle boundary, $r = r_C$, from the elementary solutions of a homogeneous core of density $\rho_C$. We write $\pmb{y} = (y_1, \dots, y_6)$ for the radial and tangential displacement, the radial and tangential stress, the potential and its gradient. A fluid core carries no shear, so $y_4 = 0$ at the CMB and the tangential displacement $y_2$ may jump across it. In both core models below the first two columns are elementary solutions of the core, and the third column is the free-slip vector $\pmb{e}_2 = (0, 1, 0, 0, 0, 0)^T$, which carries that jump. For a core in hydrostatic equilibrium ($\sigma = 0$) \citep{sabadini2016global},
\begin{equation}\label{eq:IC_liquid}
    \pmb{I}_C^{\text{liquid}} =
    \begin{pmatrix}
    -r_C^{\,n}/g_C            & 1                    & 0 \\
    0                          & 0                    & 1 \\
    0                          & \rho_C g_C           & 0 \\
    0                          & 0                    & 0 \\
    -r_C^{\,n}                 & 0                    & 0 \\
    -2(n-1)\, r_C^{\,n-1}      & -4\pi G \rho_C       & 0
    \end{pmatrix},
\end{equation}
where $g_C$ is the gravitational acceleration at the CMB. The first column is the potential perturbation of the core, the second a radial displacement of the CMB with its load and gravity change, and the third the free-slip vector. For an oscillating compressible fluid core ($\sigma \neq 0$, $\mu_C = 0$) the elementary solutions are \citep{TAKEUCHI1972217}
\begin{equation}\label{eq:IC_inertial_liquid}
    \pmb{I}_C^{\text{inertial}} =
    \begin{pmatrix}
    n\, r_C^{\,n-1}                                   & -\dfrac{r_C^{\,n+1}}{2n+3}\left(\tfrac{1}{2} n h\, \psi_n + f\, \varphi_{n+1}\right) & 0 \\[0.8em]
    r_C^{\,n-1}                                       & -\dfrac{r_C^{\,n+1}}{2n+3}\left(\tfrac{1}{2} h\, \psi_n - \varphi_{n+1}\right)      & 1 \\[0.8em]
    0                                                 & -K_C\, f\, r_C^{\,n}\, \varphi_n                                                     & 0 \\[0.8em]
    0                                                 & 0                                                                                     & 0 \\[0.8em]
    (n\gamma - \sigma^2)\, r_C^{\,n}                  & \left(v_P^2 f - \dfrac{3\gamma f\, r_C^2}{2(2n+3)}\, \psi_n\right) r_C^{\,n}         & 0 \\[0.8em]
    \big(2n(n-1)\gamma - (2n+1)\sigma^2\big)\, r_C^{\,n-1} & \left((2n+1) v_P^2 f - \dfrac{3\gamma \big((2n+1) f - n h\big) r_C^2}{2(2n+3)}\, \psi_n\right) r_C^{\,n-1} & 0
    \end{pmatrix}.
\end{equation}
The first column is the regular solution (the $k \to 0$ branch), the second the oscillating Bessel solution, and the third the free-slip vector. The parameters are
\begin{equation}
    \gamma = \frac{4\pi G \rho_C}{3}, \qquad
    v_P^2 = \frac{K_C}{\rho_C}, \qquad
    f = -\frac{\sigma^2}{\gamma}, \qquad
    h = f - (n+1), \qquad
    k^2 = \frac{1}{v_P^2}\left(\sigma^2 + 4\gamma - \frac{n(n+1)\gamma^2}{\sigma^2}\right),
\end{equation}
with $K_C$ the bulk modulus of the core, and the Bessel terms, evaluated at $x = k r_C$, are
\begin{equation}
    \varphi_n(x) = \frac{(2n+1)!!}{x^n}\, j_n(x), \qquad
    \psi_n(x) = \frac{2(2n+3)}{x^2}\big(1 - \varphi_n(x)\big),
\end{equation}
where $j_n$ is the spherical Bessel function of the first kind, and $\varphi_n, \psi_n \to 1$ as $x \to 0$. At tidal frequencies $k^2 < 0$, so $j_n(k r_C)$ grows exponentially. We divide the second column by $j_n(k r_C)$, which leaves its direction unchanged. 

The fluid core is solved with the inertial solution of Eq.~\ref{eq:IC_inertial_liquid} at all forcing frequencies; it tends to the static solution of Eq.~\ref{eq:IC_liquid} as $\sigma \to 0$.

\section{Numerical Strategy}\label{sec:numerical_strats}

Traditionally, the boundary value problem given in Equation~\ref{eq:BVP} is solved using the shooting method approach \citep{Hay_2019}. However, the shooting method diverges quickly in partial melts \citep{KORENAGA2025116756}. A more stable approach is described in \citet{kobayashi2007new}, and is based on the Henyey approach commonly used in stellar structure and evolution codes \citep{henyey1959method}. The Henyey method restructures the boundary value problem into a set of finite difference equations that must be satisfied simultaneously with the core and surface boundary conditions, which makes it much less prone to divergence. To keep the motion matrix and the matrices derived from it well conditioned, we scale all constants and variables in the equations of motion to moderate non-dimensional values. Length is scaled by the radius of the modeled interior $R_0$, mass by its total enclosed mass $M_0$, and the gravitational constant by $G_0 = G$, so that $G = 1$ in scaled units, with $G = 6.6743 \times 10^{-11}$\,m$^3$\,kg$^{-1}$\,s$^{-2}$ \citep{RevModPhys.97.025002}. It follows that density is scaled by $\rho_\ast = M_0/R_0^3$, frequency by $\sigma_0 = \sqrt{G_0 \rho_\ast}$, gravity by $g_0 = G_0 M_0/R_0^2$, the shear and bulk moduli by $\mu_0 = g_0 \rho_\ast R_0$, viscosity by $\eta_0 = \mu_0/\sigma_0$, and permeability by $k_0 = R_0^2$.

We give the description for the poro-viscoelastic system with a general inhomogeneous term $\pmb{f}_{n,m}(r)$ (Eq.~\ref{eq:BVP}). The porous interfaces will enter as such a term. Both the $6\times6$ and the $8\times8$ systems are solved in the common ordering
\begin{equation}\label{eq:y_order}
    \pmb{y}_{n,m} = (U_{n,m} , V_{n,m} , -\Phi_{n,m} , P_{n,m},  X_{n,m} , Y_{n,m}, \Psi_{n,m}, W_{n,m})^T ,
\end{equation}
obtained from Eq.~\ref{eq:y_functions} by a permutation that is applied to the state vector and to the motion matrix alike. We write $\pmb e_k$ for the $k$-th unit vector of $\mathbb{C}^8$, with $\pmb e_P = \pmb e_4$ and $\pmb e_W = \pmb e_8$, and $(\pmb y_n)_P = \pmb e_P^T\pmb y_n$, $(\pmb y_n)_W = \pmb e_W^T\pmb y_n$ for the pore pressure and relative melt flux at node $n$. A non-porous layer carries the six components $\pmb\iota^T\pmb y$, where $\pmb\iota \in \mathbb{R}^{8\times 6}$ embeds $(U,V,-\Phi,X,Y,\Psi)$ into slots $(1,2,3,5,6,7)$ and leaves $P$ and $W$ at zero. The surface conditions then act on the lower half of $\pmb y$.

To solve Equation~\ref{eq:BVP} numerically, we approximate it by the second-order (trapezoidal) difference equations
\begin{equation}
    \pmb{y}_{n+1} - \pmb{y}_{n} = \frac{\Delta r_n}{2} \left[ (\pmb{A}_{n+1} \pmb{y}_{n+1} - \pmb{f}_{n+1}) + (\pmb{A}_n \pmb{y}_n - \pmb{f}_n) \right],
\end{equation}
where $\pmb{y}_n$ and $\pmb{A}_n$ are evaluated at the nodes $r_n$ ($n = 1, \dots , N$) and $\Delta r_n = r_{n+1} - r_n$. Rearrangement gives
\begin{equation}\label{eq:normalmodesol}
    \pmb{C}_n \pmb{y}_n + \pmb{D}_{n+1} \pmb{y}_{n+1} = \pmb{g}_n
\end{equation}
with
\begin{equation}
    \pmb{C}_n = \pmb{I} + \frac{\Delta r_n}{2} \pmb{A}_n, \qquad
    \pmb{D}_{n+1} = -\pmb{I} + \frac{\Delta r_n}{2} \pmb{A}_{n+1},
\end{equation}
and the inhomogeneous vector
\begin{equation}\label{eq:inhomogeneneous_vector}
    \pmb{g}_n = \int_{r_n}^{r_{n+1}} \pmb f \, dr.
\end{equation}
On the non-porous side of a porous interface the porous slots are embedding zeros. At the top of a porous layer the $P$ and $W$ diagonal entries of $-\pmb I$ in $\pmb D_{n+1}$ are removed. At the base only the $P$ entry of $\pmb I$ in $\pmb C_n$ is removed, so that the $W$ row of $\pmb C_n$ reads $(\pmb y_n)_W$, which the embedding sets to zero.

At the core-mantle boundary, the modal solution is a superposition of the elementary core solutions, $\pmb{y}(r_C^+) = \pmb{I}_C\,\pmb{C}$, where $\pmb{I}_C \in \mathbb{C}^{M\times N_C}$ is the matrix whose $N_C$ columns are the elementary solutions, regular at $r=0$, evaluated at the core-mantle boundary $r_C$, and $\pmb{C}\in\mathbb{C}^{N_C}$ is the vector of unknown weights. For a solid core $M=6$ and $N_C=3$. For a fluid core, $\pmb I_C$ is the matrix of Eq.~\ref{eq:IC_inertial_liquid} extended by the components left free at the core-mantle boundary (Section~\ref{sec:core_vectors}): the tangential displacement, and in addition the pore pressure of a mush, giving $M=6$, $N_C=3$ or $M=8$, $N_C=4$. The weights are eliminated: $\pmb{y}(r_C^+)=\pmb{I}_C\pmb{C}$ for some $\pmb{C}$ if and only if $\pmb{y}(r_C^+)$ lies in the column space of $\pmb{I}_C$, i.e.\ is annihilated by every vector in the left null space of $\pmb{I}_C$. Writing $B_1\in\mathbb{C}^{(M-N_C)\times M}$ for a matrix whose rows span that left null space, the CMB condition takes the compact form
\begin{equation}\label{eq:lower_bound}
    B_1\,\pmb{y}(r_C^+) = 0, \qquad B_1\,\pmb{I}_C = 0, \qquad \pmb y(r_C^+) = \left(\pmb I - h_1\pmb A_1\right)\pmb y_1 ,
\end{equation}
where $\pmb y(r_C^+)$ is the innermost node extrapolated over the distance $h_1 = r_1 - r_C$ to the CMB, in the same way as at an interface (Eq.~\ref{eq:face_values}). $B_1$ is obtained as an orthonormal basis of the left null space from a singular value decomposition,
\begin{equation}\label{eq:B1_nullspace}
    B_1^\top = \operatorname{nullspace}\!\left(\pmb{I}_C^\top\right), \qquad B_1^\top \in \mathbb{C}^{M\times(M-N_C)},
\end{equation}
so that no sub-block of $\pmb{I}_C$ is inverted, and a degeneracy among the elementary solutions appears as a rank deficiency.

The outer boundary conditions are
\begin{equation}\label{eq:upper_bound}
    B_N \pmb{y}(R) = \pmb b, \qquad \pmb y(R) = \left(\pmb I + h_N\pmb A_N\right)\pmb y_N, \qquad
    B_N =
    \begin{pmatrix}
    0 & 0 & 0 & 0 & 1 & 0 & 0 & 0 \\
    0 & 0 & 0 & 0 & 0 & 1 & 0 & 0 \\
    0 & 0 & 0 & 0 & 0 & 0 & 1 & 0 \\
    0 & 0 & 0 & 0 & 0 & 0 & 0 & 1 \\
    \end{pmatrix},
\end{equation}
where $\pmb y(R)$ is the outermost node extrapolated over $h_N = R - r_N$ to the surface, from which the Love numbers are also read, $\pmb b$ holds the right-hand sides of Equations~\ref{eq:bound}--\ref{eq:bound_14} for $X$, $Y$ and $\Psi$, and $W = 0$ for a porous surface layer (an impermeable surface). For a solid or fluid surface layer the last row is dropped and the remaining $3\times6$ matrix $B_N\pmb\iota$ acts on $\pmb\iota^T\pmb y$.

The difference equations (Eq.~\ref{eq:normalmodesol}) and the boundary conditions (Eqs.~\ref{eq:lower_bound} and \ref{eq:upper_bound}) form the complete system
\begin{equation}\label{eq:system}
    \begin{pmatrix}
    B_1(\pmb I - h_1\pmb A_1) \\
    C_1 & D_2 \\
        & C_2 & D_3 \\
        &&\ddots & \ddots \\
        &&&        C_{N-1} & D_N \\
    &&&&B_N(\pmb I + h_N\pmb A_N)
    \end{pmatrix}
    \begin{pmatrix}
    \pmb{y} (r_1) \\
    \pmb{y} (r_2) \\
    \pmb{y} (r_3) \\
    \vdots \\
    \pmb{y}(r_{N-1}) \\
    \pmb{y}(r_N)
    \end{pmatrix}
    = \begin{pmatrix}
    0 \\
    \pmb{g}_1 \\
    \pmb{g}_2 \\
    \vdots \\
    \pmb{g}_{N-1} \\
    \pmb b
    \end{pmatrix},
\end{equation}
where blank entries are zero. This has the form $\mathcal{H} \pmb{y} = \pmb{b}$, with $\mathcal{H}$ of dimension up to $8N \times 8N$ and $N$ of order $10^4$ nodes for the grids used here, so a direct inversion is computationally expensive. Following \citet{kobayashi2007new}, we exploit the banded structure and write the system in block form,
\begin{equation}\label{eq:system_henyey}
    \begin{pmatrix}
    S_1 & Q_1 \\
    P_2 & S_2 & Q_2 \\
    & \ddots & \ddots & \ddots \\
    & & P_{N-1} & S_{N-1} & Q_{N-1} \\
    & & & P_N & S_N
    \end{pmatrix}
    \begin{pmatrix}
    \pmb{y} (r_1) \\
    \pmb{y} (r_2) \\
    \vdots \\
    \pmb{y}(r_{N-1}) \\
    \pmb{y}(r_N)
    \end{pmatrix}
    = \begin{pmatrix}
    \pmb{m}_1 \\
    \pmb{m}_2 \\
    \vdots \\
    \pmb{m}_{N-1} \\
    \pmb{m}_N
    \end{pmatrix},
\end{equation}
with
\begin{align}
    P_n &\equiv
    \begin{bmatrix}
    C^{l}_{n-1} \\
    0
    \end{bmatrix},
    \quad
    S_n \equiv
    \begin{bmatrix}
    D^{l}_n \\
    C^{u}_n
    \end{bmatrix},
    \quad
    Q_n \equiv
    \begin{bmatrix}
    0 \\
    D^{u}_{n+1}
    \end{bmatrix},
    \quad
    \pmb{m}_n \equiv
    \begin{bmatrix}
    \pmb{g}^{l}_{n-1} \\
    \pmb{g}^{u}_{n}
    \end{bmatrix},
\end{align}
for $n = 2, \ldots, N-1$, where superscripts $u$ and $l$ denote the upper and lower halves. The first block row has $S_1 = [B_1(\pmb I - h_1\pmb A_1); C_1^u]$, $Q_1 = [0; D_2^u]$ and $\pmb m_1 = [0; \pmb g_1^u]$, and the last has $P_N = [C^l_{N-1}; 0]$, $S_N = [D^l_N; B_N(\pmb I + h_N\pmb A_N)]$ and $\pmb m_N = [\pmb g^l_{N-1}; \pmb b]$. Each node keeps its own size, $M_n = 6$ (solid, fluid) or $8$ (mush), so $S_n$ is $M_n\times M_n$, and $P_n$ and $Q_n$ are rectangular where the size changes. Block row $n$ thus contains the lower half of the difference equation of cell $n-1$ and the upper half of that of cell $n$.

Eliminating the unknowns from the core upwards gives the recursion
\begin{equation}\label{eq:inhom_recursive}
    \pmb y_n = M_n + R_n \pmb y_{n+1},
\end{equation}
with
\begin{equation}\label{eq:recursion}
    X_n = P_n R_{n-1} + S_n, \qquad
    R_n = -X_n^{-1} Q_n, \qquad
    M_n = X_n^{-1} \left[\pmb{m}_n - P_n M_{n-1}\right],
\end{equation}
and $R_1 = -S_1^{-1} Q_1$, $M_1 = S_1^{-1} \pmb{m}_1$. In the implementation a pseudo-inverse replaces the inverse at the first node of each uniform segment and in $S_1^{-1}$ for a porous layer on the core. It equals the inverse whenever the matrix is non-singular.

If the source depends on the solution itself, $\pmb g_n = K^C_n \pmb y_n + K^D_n \pmb y_{n+1} + \pmb g_n^\text{ext}$, the self-referencing part is moved to the left-hand side of Eq.~\ref{eq:normalmodesol}, $\pmb C_n \to \pmb C_n - K^C_n$ and $\pmb D_{n+1} \to \pmb D_{n+1} - K^D_n$. In our problem the only sources are the interface terms, which are self-referencing (Section~\ref{sec:general_interface}), so $\pmb g_n^\text{ext} = 0$, $M_1 = 0$ and, by induction, $M_n = 0$ for $n = 1, \ldots, N-1$. The surface forcing $\pmb b$ enters only through $\pmb m_N$ in the last block row.

\subsection{General interface closure}\label{sec:general_interface}

A planet in this model is a stack of solid, mush and fluid layers in any order, on a solid or fluid core. At every change of material some components of $\pmb y$ jump while others are continuous. We derive one closure for all interfaces, so the physics of a particular interface enters only as a short list of conditions (Table~\ref{tab:interface_conditions}).

Let the interface $r_i$ lie in the cell $(r_n, r_{n+1})$, on the face where the material properties of the discretized profile change. We write the jump across it as $[\pmb y]_i = \pmb y(r_i^+) - \pmb y(r_i^-)$. In Eq.~\ref{eq:BVP} a jump is the singular inhomogeneous term $\pmb f(r) = -[\pmb y]_i\,\delta_\mathrm{D}(r - r_i)$, with $\delta_\mathrm{D}$ the Dirac distribution. Integrated over the cell it enters Eq.~\ref{eq:inhomogeneneous_vector} as
\begin{equation}\label{eq:g_interface}
    \pmb g_n = \int_{r_n}^{r_{n+1}} \pmb f \, dr = -[\pmb y]_i .
\end{equation}
The two halves of the trapezoidal step extrapolate each node to the face,
\begin{equation}\label{eq:face_values}
    \pmb y^- \equiv \pmb y(r_i^-) = \pmb C_n\pmb y_n = \pmb y_n + h^-\pmb A_n\pmb y_n, \qquad
    \pmb y^+ \equiv \pmb y(r_i^+) = -\pmb D_{n+1}\pmb y_{n+1} = \pmb y_{n+1} - h^+\pmb A_{n+1}\pmb y_{n+1},
\end{equation}
with $h^- = r_i - r_n$ and $h^+ = r_{n+1} - r_i$ the distances from the two nodes to the face, so that the difference equation of the cell (Eq.~\ref{eq:normalmodesol}) reads $ \pmb y^- - \pmb y^+ = -[\pmb y]_i$. Without an interface, this is continuity at the face. By absorbing the jump, i.e. by setting $K^C_n = (\pmb I - \pmb L)\,\pmb C_n$ and $K^D_n = (\pmb I - \pmb G)\,\pmb D_{n+1}$, an interface can be written as a set of linear conditions on the face values as
\begin{equation}\label{eq:interface_LG}
    \pmb L\,\pmb y^- = \pmb G\,\pmb y^+ ,
\end{equation}
in which each row is one physical statement. Either continuity of a component $k$, $\pmb e_k^T\pmb y^- = \pmb e_k^T\pmb y^+$, or a condition that replaces it, such as zero shear traction on the fluid side of a free-slip face, $0 = \pmb e_Y^T\pmb y^+$. A component that does not exist on one side, such as the pore pressure in a solid, is zero there. Substituting Eq.~\ref{eq:face_values} gives the difference equation of the interface cell,
\begin{equation}\label{eq:interface_cell}
    \hat{\pmb C}_n\,\pmb y_n + \hat{\pmb D}_{n+1}\,\pmb y_{n+1} = 0, \qquad
    \hat{\pmb C}_n = \pmb L\,\pmb C_n, \qquad \hat{\pmb D}_{n+1} = \pmb G\,\pmb D_{n+1}.
\end{equation}
For $\pmb L = \pmb G = \pmb I$ this is the ordinary cell. The interface must supply as many conditions as keep the system square. With $M^-$ and $M^+$ components on the two sides,
\begin{equation}\label{eq:interface_count}
    x = \frac12\left(M^- + M^+\right).
\end{equation}
Every component present on both sides gives one condition, either continuity or the statement that replaces it. The remaining $\tfrac12|M^+ - M^-|$ constrain components that exist on one side only, such as $W^+ = 0$ at a solid $\to$ mush face. Each condition is one row of Eq.~\ref{eq:interface_cell}, written with $y_k^- = \pmb e_k^T\pmb C_n\pmb y_n$ and $y_k^+ = -\pmb e_k^T\pmb D_{n+1}\pmb y_{n+1}$. It takes the place in the cell of the continuity row it replaces. The block row $n$ for $U$, $V$, $\Phi$ and for the porous row of a mush below the face, and the block row $n+1$ for $X$, $Y$, $\Psi$ and for the porous row of a mush above.

\subsection{Interface conditions}\label{sec:interface_conditions}

\begin{figure}[htbp]
    \centering
    \includegraphics[width=\linewidth]{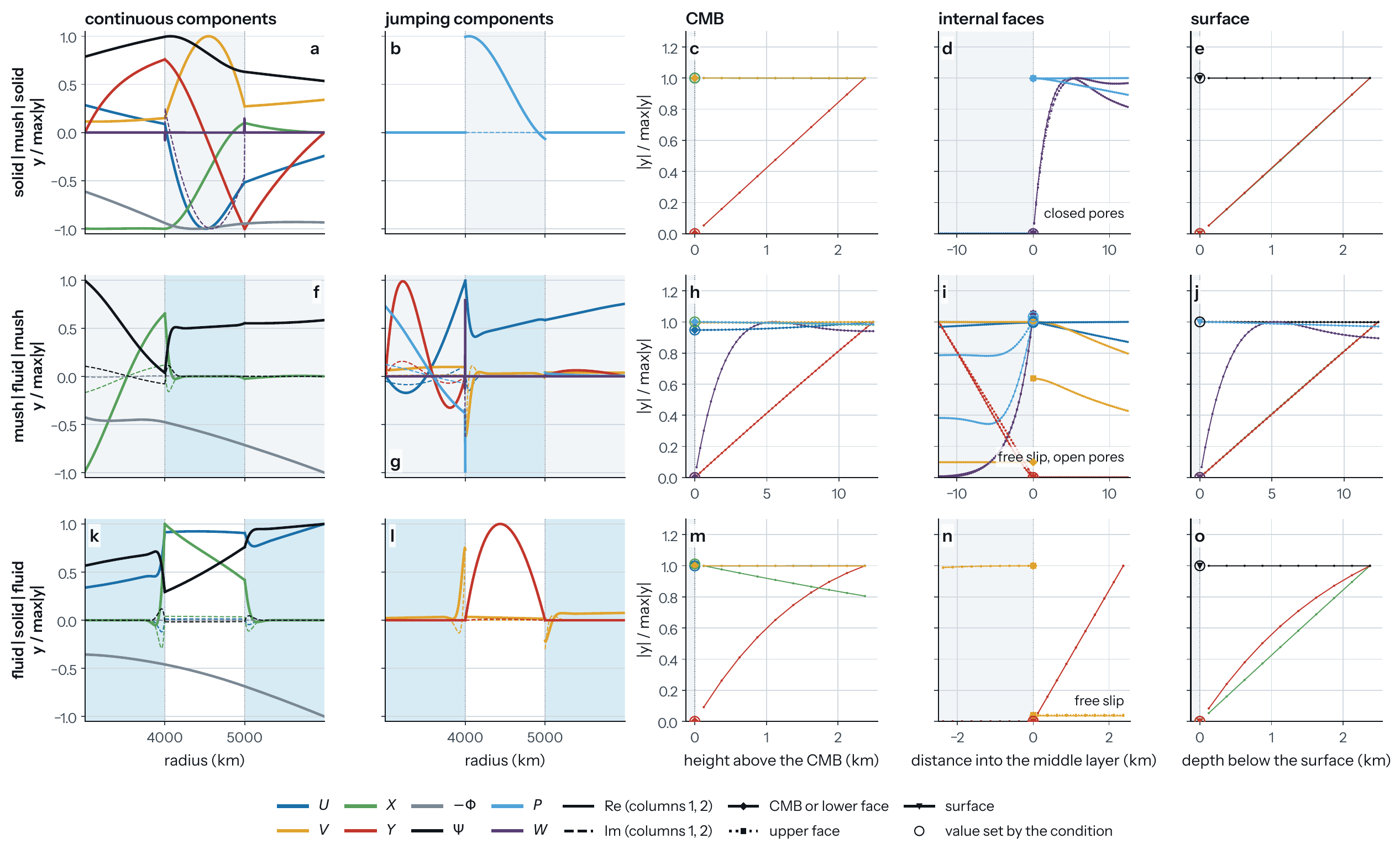}
    \caption{Interface conditions of the drag-poro-viscoelastic model on a test planet ($R = 6000$~km, liquid core of 3000~km, $\sigma = 10^{-5}$~rad\,s$^{-1}$, degree 2, $\Delta r = 0.25$~km). Each row is a three-layer mantle of equal thickness. Together the rows contain every interface between solid, mush and fluid in both orders, the core-mantle boundary below each phase and the surface above each phase. The first two columns show the real (solid) and imaginary (dashed) parts of the components that are continuous across all faces and of those that jump, each normalized by its maximum modulus. Shading marks solid (none), mush (grey), and fluid (blue). The last three columns show the modulus near the CMB, near the two internal faces and near the surface on the scale of the Darcy boundary layer ($\delta \approx 3.1$~km). Filled markers are the face values of the solution and open circles the values set by the interface or boundary condition: free slip at the CMB and at every solid/mush--fluid face, closed pores at solid--mush faces and at a porous surface, open pores at mush--fluid faces, and a free surface. The two agree to within $1.5 \times 10^{-8}$, and the tidal heating balances the tidal work to within $3 \times 10^{-5}$ in all three cases.}
    \label{fig:interface_solution_vector}
\end{figure}

Table~\ref{tab:interface_conditions} lists the conditions that replace continuity at the interfaces used in this work. They follow from three physical statements:
\begin{itemize}
    \item \emph{Free slip.} A fluid carries little shear, so at an interface between a solid or mush and a fluid the tangential traction vanishes on both sides, $Y^- = Y^+ = 0$, and the tangential displacement $V$ may jump. 
    \item \emph{Closed pores.} No melt crosses the face, $W = 0$ on the porous side, and the pore pressure $P$ is free. This is the top and base closure of \citet{hay2025}.
    \item \emph{Open pores.} The melt that leaves the matrix enters the fluid, so the radial displacement of the fluid equals that of the mixture plus the relative melt flux, $U_f = U_s + W$, and the pore pressure equals the fluid pressure, $P = -X_f$.
\end{itemize}
Figure~\ref{fig:interface_solution_vector} shows the evolution of the components of solution vector across these interfaces.

\begin{table*}[tb]
    \centering
    \small
    \caption{Interface conditions used in this work. Superscripts $-$ and $+$ denote the face values below and above the interface (Eq.~\ref{eq:face_values}). All components present on both sides and not listed are continuous. Fluid layers use the Rayleigh drag of Eq.~\ref{eq:A_drag}. The fluid core has the four intrinsic + two consumed interface components of Eq.~\ref{eq:IC_inertial_liquid}. Each face between two layers is listed in both directions, and the two sets of conditions are mirror images. $x$ is the number of conditions, $\tfrac12(M^- + M^+)$ (Eq.~\ref{eq:interface_count}).}
    \label{tab:interface_conditions}
    \begin{tabular}{lllll}
        \hline
        below $\to$ above & options & conditions replacing continuity & free & $x$ \\
        \hline
        fluid core $\to$ solid & free slip & $Y^+ = 0$ & $V^+$ & 5 \\
        fluid core $\to$ mush & free slip, closed pores & $Y^+ = 0$, $W^+ = 0$ & $V^+$, $P^+$ & 6 \\
        fluid core $\to$ fluid & free slip & $Y^+ = 0$ & $V^+$ & 5 \\
        solid $\to$ mush & closed pores & $W^+ = 0$ & $P^+$ & 7 \\
        mush $\to$ solid & closed pores & $W^- = 0$ & $P^-$ & 7 \\
        solid $\to$ fluid & free slip & $Y^- = 0$, $Y^+ = 0$ & $V$ & 6 \\
        fluid $\to$ solid & free slip & $Y^- = 0$, $Y^+ = 0$ & $V$ & 6 \\
        mush $\to$ fluid & free slip, open pores & $Y^- = 0$, $Y^+ = 0$, $U^+ = U^- + W^-$, $P^- + X^+ = 0$ & $V$, $P^-$, $W^-$ & 7 \\
        fluid $\to$ mush & free slip, open pores & $Y^- = 0$, $Y^+ = 0$, $U^- = U^+ + W^+$, $P^+ + X^- = 0$ & $V$, $P^+$, $W^+$ & 7 \\
        \hline
        solid, fluid $\to$ surface & & $X^-, Y^-, \Psi^-$ from Eq.~\ref{eq:bound} & & 3 \\
        mush $\to$ surface & closed pores & as above, and $W^- = 0$ & $P^-$ & 4 \\
        \hline
    \end{tabular}
\end{table*}

The Darcy heating is concentrated in poroelastic boundary layers at impermeable boundaries. From the dominant $P$--$W$ block of $\pmb A_n$, $A_{PW} \simeq -i\sigma\eta_\mathrm{liq}/k$ and $A_{WP} \simeq -(S + \alpha^2/\beta_d)$, so $P'' \simeq  A_{PW}A_{WP}\,P = q^2 P$ with $q^2 = i\sigma\eta_\mathrm{liq}(S + \alpha^2/\beta_d)/k$. Writing $q^2 = i a$ with $a = \sigma\eta_\mathrm{liq}/(k M_\mathrm{B})$ and $M_\mathrm{B}^{-1} = S + \alpha^2/\beta_d$, we have
\begin{equation}
    q = \sqrt{a}\,e^{i\pi/4} = \sqrt{\frac{a}{2}}\,(1+i),
\end{equation}
so that the homogeneous solutions $\propto \exp\left[\pm(1+i)\,r/\delta\right]$ oscillate and decay over the length
\begin{equation}\label{eq:delta}
    \delta = \frac{1}{\mathfrak{R}[q]} = \sqrt{\frac{2}{a}} = \sqrt{\frac{2 k M_\mathrm{B}}{\eta_\mathrm{liq}\,\sigma}},
\end{equation}
with $M_\mathrm{B}$ the effective Biot modulus.

\section{Associated Legendre Functions}\label{sec:legendre_fn}

The assumed convention for the associated Legendre functions is given in Chapter 8 of \citet{abramowitz1965handbook}. The unnormalized functions are written as
\begin{equation}
    \bar{P}_n^m = \frac{(-1)^m}{2^n n!} (1-\mu^2)^{(m/2)} \partial_\mu^{(n+m)} (\mu^2 - 1)^n, 
\end{equation}
and are solution of the Legendre equation
\begin{equation}
    \partial_\mu [(1-\mu^2) \partial_\mu \bar{P}_n^m] + \left[ n(n+1) - \frac{m^2}{1-\mu^2}\right] \bar{P}_n^m = 0.
\end{equation}
The normalized Legendre functions, $P_n^m$, satisfy the normalization condition
\begin{equation}
    \int_{-1}^1 P_n^m P_k^m d\mu = \delta_{n,k},
\end{equation}
so that
\begin{equation}
    P_n^m (\mu) = \sqrt{\frac{2n+1}{2}\frac{(n-m)!}{(n+m)!}} \bar{P}_n^m (\mu).
\end{equation}

\section{Global Heating Distribution}\label{sec:glob_heating_dist}

This appendix outlines the governing equations used to derive the local, volumetric tidal dissipation rates $\dot{E}(r, \theta, \phi)$ (W\,m$^{-3}$) from the radial vector of $y$-functions in a two-phase, drag-poro-viscoelastic planetary body.

\subsection{Auxiliary Angular Functions and Harmonics}

The spatial variation on a spherical grid of colatitude $\theta$ and longitude $\phi$ is expanded using the orthonormal scalar spherical harmonics $Y_n^m(\theta, \phi) = \mathcal{N}_n^m \bar{P}_n^m(\cos\theta)\, e^{i m \phi}$, with
\begin{equation}
    \mathcal{N}_n^m = \sqrt{\frac{2n + 1}{4\pi} \frac{(n-m)!}{(n+m)!}} .
\end{equation}
To express the lateral strain components and vector fields, we define the auxiliary differential operators $X_n^m(\theta, \phi)$ and $Z_n^m(\theta, \phi)$:
\begin{align}
    X_n^m(\theta, \phi) &= -2 \left( \cot\theta \frac{\partial Y_n^m}{\partial \theta} + \csc^2\theta \frac{\partial^2 Y_n^m}{\partial \phi^2} \right) - n(n+1) Y_n^m \\
    Z_n^m(\theta, \phi) &= 2 \left( \frac{i m}{\sin\theta} \frac{\partial Y_n^m}{\partial \theta} - \cot\theta \csc\theta \frac{\partial Y_n^m}{\partial \phi} \right)
\end{align}

\subsection{Strain Tensor Components}

Using the linear combination of radial $y$-functions $y_1, y_2, y_3, y_4, y_7$, the 6 independent components of the symmetric complex strain tensor $\boldsymbol{\epsilon}$ at a given radius $r$ are \citep{sabadini2016global, hay2025}
\begin{align}
    e_{rr} &= \frac{-2\lambda_d y_1 + n(n+1)\lambda_d y_2 + r y_3 + r \alpha y_7}{\beta_d r} \, Y_n^m(\theta, \phi) \\
    e_{\theta\theta} &= \frac{1}{r} \left[ \left(y_1 - \frac{n(n+1)}{2} y_2\right) Y_n^m(\theta, \phi) + \frac{1}{2} y_2 X_n^m(\theta, \phi) \right] \\
    e_{\phi\phi} &= \frac{1}{r} \left[ \left(y_1 - \frac{n(n+1)}{2} y_2\right) Y_n^m(\theta, \phi) - \frac{1}{2} y_2 X_n^m(\theta, \phi) \right] \\
    e_{r\theta} &= \frac{1}{2\mu} y_4 \frac{\partial Y_n^m}{\partial \theta} \\
    e_{r\phi} &= \frac{1}{2\mu \sin\theta} y_4 \frac{\partial Y_n^m}{\partial \phi} \\
    e_{\theta\phi} &= \frac{1}{2r} y_2 Z_n^m(\theta, \phi).
\end{align}

\subsection{Fluid Pore Pressure and Relative Melt Flux}

In regions containing melt ($v > 0$), the complex fluid pore pressure field $p_f(r, \theta, \phi)$ is directly governed by $y_7$ \citep{hay2025}
\begin{equation}
    p_f(r, \theta, \phi) = y_7(r) \, Y_n^m(\theta, \phi).
\end{equation}
The melt flux relative to the matrix, $\mathbf{w} = (w_r, w_\theta, w_\phi)^T$, is calculated via \citep{hay2025}
\begin{align}
    w_r(r, \theta, \phi) &= y_8(r) \, Y_n^m(\theta, \phi), \\
    w_\theta(r, \theta, \phi) &= y_9(r) \frac{\partial Y_n^m}{\partial \theta}, \\
    w_\phi(r, \theta, \phi) &= \frac{y_9(r)}{\sin\theta} \frac{\partial Y_n^m}{\partial \phi},
\end{align}
where the auxiliary tangential melt flux function $y_9(r)$ is expressed in terms of the forcing frequency $\sigma$, melt volume fraction $v$, melt viscosity $\eta_\mathrm{liq}$, melt density $\rho_\mathrm{liq}$, and permeability $k$ as \citep{hay2025}
\begin{equation}
    y_9(r) = \frac{i k}{\sigma \eta_\mathrm{liq} r}\left(\rho_\mathrm{liq} g y_1 - \rho_\mathrm{liq} y_5 + \frac{\rho_\mathrm{liq} g}{v} y_8 + y_7\right).
\end{equation}

\subsection{Matrix Displacement}

The displacement of the matrix $\mathbf{u} = (u_r, u_\theta, u_\phi)^T$ follows from the radial and tangential displacement functions
\begin{align}
    u_r(r, \theta, \phi) &= y_1(r) \, Y_n^m(\theta, \phi), \\
    u_\theta(r, \theta, \phi) &= y_2(r) \frac{\partial Y_n^m}{\partial \theta}, \\
    u_\phi(r, \theta, \phi) &= \frac{y_2(r)}{\sin\theta} \frac{\partial Y_n^m}{\partial \phi}.
\end{align}

\subsection{Local Volumetric Heat Generation Rates}

The total local volumetric heating rate $\dot{E}_{\text{tot}}$ is split into four dissipation mechanisms
\begin{equation}
    \dot{E}_{\text{tot}}(r, \theta, \phi) = \dot{E}_\mu + \dot{E}_\kappa + \dot{E}_l + \dot{E}_d
\end{equation}
Shear dissipation results from viscous phase lags in the solid matrix shear modulus $\mu(r)$ \citep{sabadini2016global, hay2025}
\begin{equation}
    \dot{E}_\mu = \sigma \, \mathfrak{I}[\mu(r)] \left( \sum_{i=1}^3 \vert{}e_{ii}\vert{}^2 + 2\sum_{i < j} \vert{}e_{ij}\vert{}^2 - \frac{1}{3} \left\vert{} \sum_{i=1}^3 e_{ii} \right\vert{}^2 \right).
\end{equation}
Compaction heating accounts for volumetric matrix deformation and matrix-pore coupling
\begin{equation}
    \dot{E}_\kappa = \frac{1}{2}\sigma \left( \mathfrak{I}[\kappa_b(r)] \left\vert{} \text{tr}(\boldsymbol{\epsilon}) \right\vert{}^2 - \mathbb{I}_{\{v > 0\}} \left( \mathfrak{I}[S] \left\vert{} p_f \right\vert{}^2 + 2\,\mathfrak{I}[\alpha]\, \mathfrak{R}\!\left[ p_f \, \text{tr}(\boldsymbol{\epsilon})^{*} \right] \right) \right),
\end{equation}
where $\text{tr}(\boldsymbol{\epsilon}) = e_{rr} + e_{\theta\theta} + e_{\phi\phi}$, and $\kappa_b = \kappa_d$ in porous layers and $\kappa_b = \kappa$ elsewhere. For real $\kappa_\mathrm{sol}$ and $\kappa_\mathrm{liq}$ this equals $\frac{1}{2}\sigma\,\mathfrak{I}[\kappa_d]\,\vert{}\text{tr}(\boldsymbol{\epsilon}) + p_f/\kappa_\mathrm{sol}\vert{}^2$ \citep{sabadini2016global, hay2025}. Damping from the relative motion between viscous melt and the porous matrix generates friction according to Darcy's law \citep{hay2025}
\begin{equation}
    \dot{E}_l = \mathbb{I}_{\{v > 0\}} \left( \frac{1}{2k}\, \sigma^2 \eta_\mathrm{liq} \left( \vert{}w_r\vert{}^2 + \vert{}w_\theta\vert{}^2 + \vert{}w_\phi\vert{}^2 \right) \right).
\end{equation}
Rayleigh drag removes momentum from the horizontal motion with the force density $-\rho\,\sigma_\text{R}\,\dot{\mathbf{u}}_h$, where $\mathbf{u}_h = (u_\theta, u_\phi)$. Based on the assumption that the radial inertia is unchanged (see Sec.~\ref{sec:fluid_tides}), $u_r$ does not enter into the work equation. The time-averaged work is
\begin{equation}
    \dot{E}_d = \mathbb{I}_{\{r \in \mathcal{D}(\sigma)\}} \left( \frac{1}{2} \rho \, \sigma_\text{R} \, \sigma^2 \left( \vert{}u_\theta\vert{}^2 + \vert{}u_\phi\vert{}^2 \right) \right),
\end{equation}
which drains the horizontal kinetic energy at the rate $2\sigma_\text{R}$. Here $\rho$ is the bulk density of the layer, and the dragged region $\mathcal{D}(\sigma)$ consists of the layers that behave like a fluid at $\sigma$.

\end{document}